\documentclass[aps,pre,twocolumn,superscriptaddress,showpacs]{revtex4-1}
\usepackage{graphicx,amsbsy,amsmath,epsfig}
\usepackage{amssymb,latexsym,wasysym,pifont,mathrsfs}
\usepackage{comment,verbatim,multirow,array,sidecap,color}
\usepackage{lineno,setspace,soul,cancel,enumerate,amsmath,mathtools}
\usepackage[normalem]{ulem}
\usepackage[percent]{overpic}

\definecolor{teal}{rgb}{0.0,0.5,0.5}

\newcommand{\ncyc}{N_{\mathrm{cyc}}}

\begin{document}

\title{System size dependence of shear band thickness in cyclically sheared glasses}

\author{Himangsu Bhaumik} 
\affiliation{Jawaharlal Nehru Center for Advanced Scientific Research, Jakkur Campus, Bengaluru 560064, India.}
\author{A. Lindsay Greer}
\affiliation{Department of Materials Science and Metallurgy, University of Cambridge, Cambridge, UK}
\author{Srikanth Sastry} 
\affiliation{Jawaharlal Nehru Center for Advanced Scientific Research, Jakkur Campus, Bengaluru 560064, India.}

\date{\today}
 
\begin{abstract}  
We perform a computational investigation of the system size dependence of strain localization in cyclically deformed glasses above the yield strain amplitude. We consider two different sets of glasses -- poorly annealed and well annealed -- and find that the properties of the shear bands within which strain gets localized do not depend on the glass preparation history. For both sets of glasses, we find that a minimum system size is required to observe a shear band in the steady state. The width of the shear band is found to depend on the system size such that the fraction of particles inside the shear band is independent of the system size. Such dependence is consistent with the jump in the energy per particle at yielding being independent of system size. The energy outside the shear band region, for both poorly annealed and well annealed glasses, approaches a ``threshold energy'' at which the nature of cyclic shear yielding has been previously shown to change qualitatively. The energies inside the shear band appear to approach the highest possible energy minima at the density within the shear band for both types of glasses. 
\end{abstract}

\maketitle 

\section{Introduction}
The mechanical response of amorphous solids—including metallic glasses, structural glasses, granular materials, foams, emulsions, and dense colloidal suspensions—under applied deformation is of central interest in understanding their rheology and failure behavior \cite{Bonn2017c,nicolas2018,Parmerminireview,ramamurty,SchallHecke2010, berthierNatRevMat2025}. At small strains, these materials exhibit a response that appears elastic, but when driven beyond the elastic regime, they undergo irreversible plastic rearrangements that culminate in yielding and flow. Depending on material preparation and underlying microscopic dynamics, yielding may occur smoothly as in ductile soft glasses \cite{lauridsenprl02,becuprl06,schallsci07}, or abruptly {\it via} strain localization and the formation of shear bands, as observed in brittle amorphous solids such as metallic glasses and oxide glasses \cite{Zhang2006,shiam2007,GREER2013MatScRep,hufnagelacmt16,guinprl04,PanNature2020}. Understanding the physics of such shear localization is essential for predicting mechanical failure across systems ranging from nanostructured materials to metallic glasses to  geological faults \cite{chestertec1998,YangPRM21,FanPRM22,uhlsr2015}.


Yielding in amorphous solids has been extensively studied experimentally, numerically, and through mesoscopic and elastoplastic models \cite{hebraMCTPRL98,maloneyPRE06a,BarratLemaitre2011,PicardEPJE2004,dahmenprl09,khandare2026}. Several works have investigated the statistics of localized plastic events (referred to some times as shear-transformation zones or STZs) and their long-range elastic interactions \cite{falkpre98,HentschelPRE2011,TalamaliCRAS2012,TyukodiPRE16}, as well as the critical, spinodal-like, or discontinuous nature of the yielding transition \cite{linpnas14,jaiswalprl16,parisipnas17,urbani2017b,ozawapnas2018,popovic2018a}. Increasing attention has also been placed on the role of glass preparation and annealing in determining the stability and nature of the yielding transition and shear banding, for both uniform, and oscillatory shear, as discussed further below  \cite{ozawapnas2018,patinetpre2020,yehprl20,BhaumikPNAS21,sastry2020models}.

Several distinct mechanisms for strain localization/shear banding have been proposed, in a range of contexts,  from the glassy rheology of complex fluids to failure in molecular glasses, such as: (i) \emph{mechanical instabilities} associated with non-monotonic steady-state constitutive curves, where a negative slope in the stress–strain-rate relation leads to coexistence of bands at different shear rates \cite{Cates1990,Cates2006,Olmsted2008}; (ii) \emph{linear instabilities} of the transient homogeneous response (e.g., stress or strain-rate evolution) that can trigger localization even when the steady-state constitutive curve is monotonic \cite{MoorcroftPRL2011,MoorcroftPRL2013}; (iii) \emph{inertia-induced kinetic heating} in dense glasses, which produces local softening and promotes steady shear localization \cite{VasishtRPJE2023}; (iv) local temperature increase within shear bands in metallic glasses \cite{LewandowskiNatMat2006}; (v) mechanisms based on \emph{free-volume evolution and thermal softening}, which have been proposed to govern the initiation of shear bands \cite{Dai2012MetlicGlassSB};  (vi) the alignment of Eshelby-like quadrupolar strain fields which organize non-affine displacements into a shear band \cite{Dasgupta2012,kumarPNAS2026,fu2026shearbandingamorphoussolids}; (vii) a consequence of the degree of annealing \cite{ozawapnas2018,popovic2018a,yehprl20,BhaumikPNAS21}, {\it etc.} 


Oscillatory or cyclic shear protocols have proven particularly powerful in revealing the interplay of annealing, rejuvenation, and yielding \cite{CohenPRL06,fioccopre13,fioccoprl14,regev2015reversibility,leishangthem2017,yehprl20,BhaumikPNAS21,sastry2020models}. 
Under cyclic deformation, poorly annealed glasses progressively anneal with increasing strain amplitude until they reach a ``threshold energy'', while well-annealed glasses exhibit a strongly discontinuous transition with minimal energy change below the yield strain \cite{BhaumikPNAS21,yehprl20}. Beyond the yielding amplitude, the glasses lose memory of their initial preparation and converge to a common steady state irrespective of the initial state. 
Computer simulations of cyclic shear yielding employing both the athermal quasistatic (AQS) shear and finite-rate, finite-temperature shear protocols have shown that yielding is accompanied by the discontinuous formation of a shear band, with differences in the local energy, density, and particle mobility \cite{parmarPRX2019} within and outside the shear bands \cite{knowltonsm14,nagamanasapre14,kawasakipre16,BhaumikPNAS21}. A distinct feature of cyclically sheared glasses, in contrast to uniform shear, is that cyclically sheared glasses {\it always} form shear bands within which strain gets localised \cite{BhaumikPNAS21}.

Despite substantial progress, key questions remain regarding the spatial characteristics of shear bands —particularly their dependence on system size and on the initial stability of the glass. Previous large system size studies \cite{parmarPRX2019} primarily focused on a single system size and on poorly annealed glasses, leaving unresolved some key questions: (i) What is the minimum system size required to sustain a persistent shear band in the steady state? (ii) How do the width, composition, and energetics of the shear band vary with system size? and (iii) To what extent do these features depend on whether the initial glass is poorly annealed or well annealed? Since cyclic shear generates regions that simultaneously age (outside the shear band) and rejuvenate (inside the shear band), understanding the system-size dependence of this coexistence is crucial for developing mesoscale theories of shear localization \cite{jaglaPRE07meso,martenssm12}. Results presented in earlier work \cite{BhaumikPNAS21} showed that the jumps in energy per particle and stress at the cyclic shear yield point remained finite for all degrees of annealing, and independent of the system size. A simple rationalization of these results would be that the shear band width scales with the linear size of the system. 

Such a possibility is consistent with the expected scenario in inhomogeneous flows \cite{Cates1990,Cates2006,Olmsted2008,Divoux2016} but at odds with observations of a characteristic thickness of the shear bands in  glasses \cite{Zhang2006}. These two scenarios represent the extremes of flow in complex fluids on the one hand and  shear banding in metallic glasses, on the other. Since athermally sheared atomic glasses studied in \cite{BhaumikPNAS21}, may be expected to conform to behavior seen in metallic glasses, with a characteristic thickness of the shear bands, the observed scaling of the shear band thickness with system size is surprising. Nevertheless, some caveats should be kept in mind. The thickness of a shear band may depend on which length scale is probed and the physical mechanism used to characterize it. While microscopy studies of metallic glasses have reported highly localized shear within bands of thickness on the order of $10–20$ nm \cite{Zhang2006}, measurements of microhardness across macroscopic shear bands have revealed much broader softened regions, extending over tens of micrometers and increasing with the shear offset \cite{PanActaMat2011,Miracle2011}. Broader localization zones may arise from non-planar shear-band geometries, the formation of secondary shear bands during propagation or local heating and associated structural softening. Thus, experimental results concerning metallic glasses may be amenable to interpretation that permit a consistent understanding of the computer simulation and experimental results. On the theoretical side, we note that a recent nonlinear theory of the shear banding instability in amorphous solids \cite{kumarPNAS2026,fu2026shearbandingamorphoussolids} predicts that the shear band width should scale with the linear size of the system, consistently with the above stated expectation, which we discuss further below.  

In this work, we address the questions indicated above concerning shear band formation by performing extensive athermal quasistatic (AQS) cyclic shear simulations on a model glass prepared across a broad range of annealing conditions and system sizes. We investigate both poorly annealed and well-annealed glasses and identify the minimum system size necessary for the emergence of a stable shear band. We find that the shear-band width increases with system size, and the fraction of particles within the shear band remains system-size independent. Moreover, for both poorly and well-annealed glasses, the energies outside the shear band converge to the threshold energy associated with the dynamical crossover temperature, whereas the energy within the shear band corresponds to the highest energy minima attainable at the given density—revealing a universal energetic structure of strain localization independent of preparation history.

\begin{figure*}[t]
 \centerline{
    \includegraphics[width=1.\linewidth]{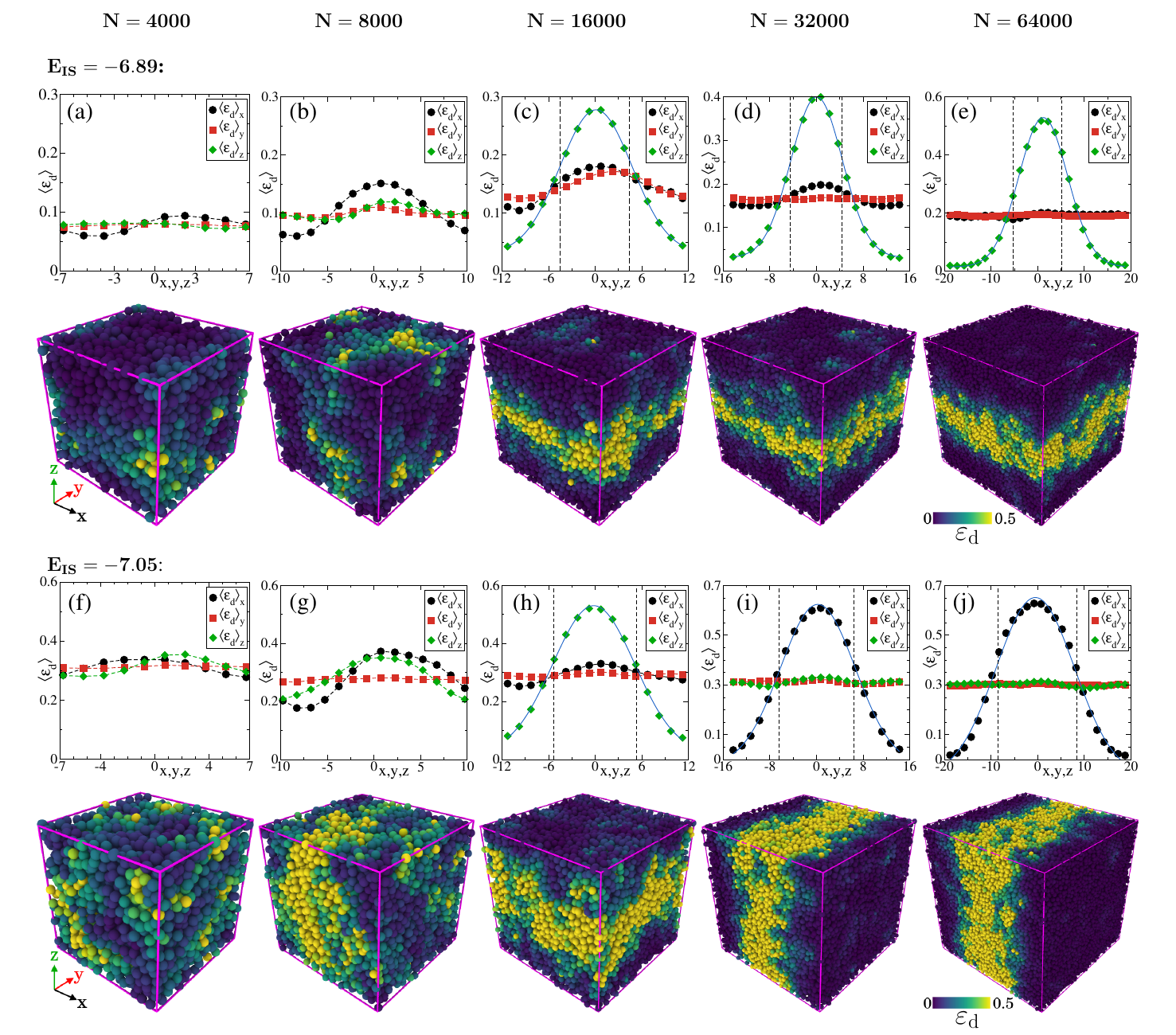}
  }
  \caption{\label{fig_ed_snap_N} Slab-wise averaged local strain, $\langle \epsilon_d\rangle$, along the different spatial directions ($x$, $y$, and $z$) for different system sizes and for two glasses with inherent structure energies $E_{IS}=-6.89$ (poorly annealed) and $E_{IS}=-7.05$ (well annealed), sheared with $\gamma_{\max}=0.08$ and $\gamma_{\max}=0.1$, respectively. Snapshots of the systems are shown, with particles coloured according to their local strain between two consecutive stroboscopic configurations. Particles with local strain greater than $0.5$ are coloured yellow. Note that a shear band appears for system sizes $N\geq16000$ for both types of glasses.
}
\end{figure*}

\section{Models:}
We study the Kob-Andersen binary (80:20) mixtures of Lennard-Jones particles. The interaction potential is truncated at a cutoff distance of $r_{c \alpha\beta}=2.5 \sigma_{\alpha \beta} $ such that both the potential and the force smoothly go to zero as given by
\begin{equation}
\begin{aligned}
    U_{\alpha \beta}(r) =& 4\epsilon_{\alpha\beta}\left[ \left(\frac{\sigma_{\alpha\beta}}{r}\right)^{12} - \left(\frac{\sigma_{\alpha\beta}}{r}\right)^{6} \right]\\
    &+ 4\epsilon_{\alpha\beta}\left[ c_{0\alpha\beta} + c_{2\alpha\beta}\left(\frac{r}{\sigma_{\alpha\beta}}\right)^2 \right], \qquad r<r_{c,\alpha\beta}\\
    =&0, \qquad r>r_{c,\alpha\beta}.
    \label{eqn:KABMLJmodel}
\end{aligned}
\end{equation}
where $\alpha,\beta \in \{A,B\}$ and the parameters $\epsilon_{AB}/\epsilon_{AA}=1.5$, $\epsilon_{BB}/\epsilon_{AA}=0.5$, $\sigma_{AB}/\sigma_{AA}=0.80$, $\sigma_{BB}/\sigma_{AA}=0.88$. Energy and length are in the units of $\epsilon_{AA}$ and $\sigma_{AA}$, respectively, and likewise, reduced units are used for other quantities. The correction terms $c_{0\alpha\beta}, c_{2\alpha\beta}$ are evaluated with the conditions that the potential and its derivative at $r_{c,\alpha\beta}$ must vanish at the cutoff.

We performed NVT molecular dynamics simulations using the Nose-Hoover thermostat at reduced density $\rho = 1.2$, for a temperature $T = 1.5$ for which the inherent structure energy (per particle) is $E_{IS}=-6.89$. In order to investigate the role of annealing, we include in our analysis the inherent structure obtained through a finite-temperature, finite-shear-rate cyclic shear annealing procedure reported in \cite{dasJCP22annealing}, with shear rate $\dot{\gamma} = 10^{-5}$, strain amplitude $\gamma_{max} = 0.035$ and simulation temperature $T=0.3$, which provide access to the low-energy state $E_{IS} = -7.05$. We consider a range of system sizes $N = 2000, 8000, 16000, 32000, 64000$ for performing a system size analysis.

These initial inherent structures are then subjected to an athermal quasi-static shearing (AQS) protocol in which two steps are involved: (i) Affine transformation by incrementing the strain by a small amount $d\gamma$ in the $xz$-direction ($x^\prime\to x+d\gamma z$, $y^\prime\to y$, $z^\prime\to z$). (ii) Energy minimization using the conjugate gradient algorithm. Choosing $d\gamma=0.0002$, the strain $\gamma$ is varied either uniformly or cyclically: $0 \to \gamma_{\rm{max}}\to -\gamma_{\rm{max}}\to 0$. Applying repeated deformation cycles for a fixed $\gamma_{\rm{max}}$ results in the glasses reaching steady states wherein the properties on average do not change.

\section{Results}
\begin{figure*}[t]
  \centerline{
    \includegraphics[width=.75\linewidth]{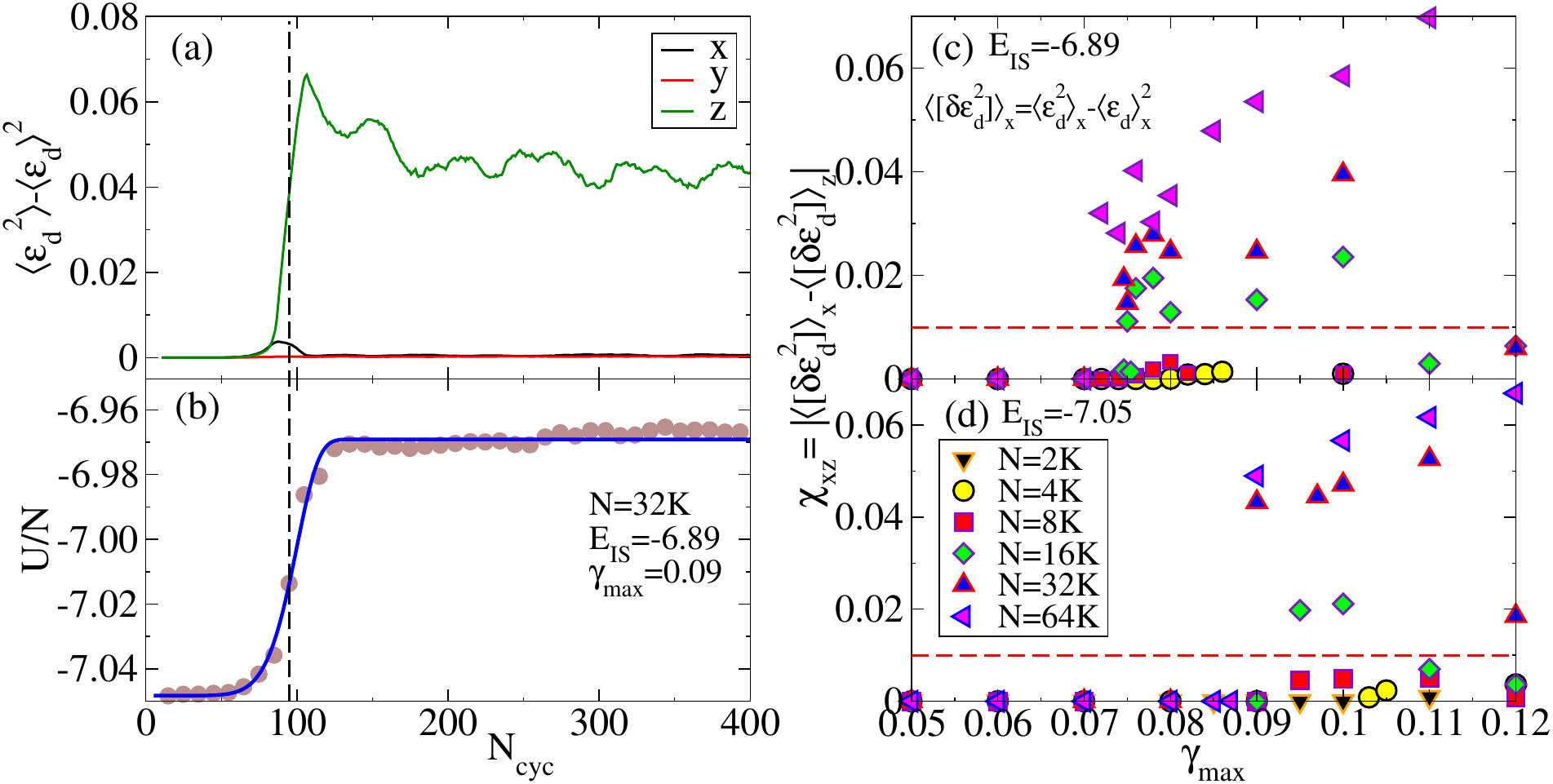}
  }
    \caption{\label{fig_ed_fluc_N} (a) Fluctuation of the slab-wise strain computed along different spatial directions against shear cycle $\ncyc$. (b) Energy per particle against $\ncyc$. The solid line is a fit to a sigmoid whose inflection (indicated by the vertical dashed line) marks the emergence of the shear band. Difference in slab-wise local strain fluctuations $\chi_{xz}$, along the shear (x) and gradient (z) directions against $\gamma_{max}$ for different system sizes for (c) $E_{IS}=-6.89$ and (d) $E_{IS}=-7.05$. The horizontal dashed line indicates a cutoff value ($=0.01$) above which shear band formation occurs. In the yielded region ($\gamma_{max}>\gamma^Y$), the difference is finite for $N \ge 16000$, indicating the formation of a shear band along one of the transverse directions. }
\end{figure*}
\subsection{Local strain: average and fluctuation}
\label{locstrainSaleroRobbins}
To characterize the shear bands, we compute the local deviatoric strain. We employ the deviatoric local strain calculation as suggested by Salerno and Robbins in Ref. \cite{salernoPRE13}. To define the strain field, first, the displacement of each atom is computed between two consecutive stroboscopic configurations. Then we obtain the derivative of the displacement field through a finite difference method. In order to do so, we perform a tetrahedral tiling for the particle positions of the previous configuration. For each tetrahedron, we find the deformation gradient tensor $\mathbf{F}$ that maps each of the old nodal separation vectors, $\vec{r}_{ab}$, $\vec{r}_{ac}$, and $\vec{r}_{ad}$ into the new ones so that, $\vec{r}^{\, \prime}_{\,ab}=\mathbf{F}\vec{r}^{\,  ab}$, $\vec{r}^{\, \prime}_{ac}=\mathbf{F}\vec{r}^{\,ac}$, $\vec{r}^{\, \prime}_{ad}=\mathbf{F}\vec{r}^{\,ad}$. These three conditions give the $9$ components of $\mathbf{F}$ uniquely for each tetrahedron. Knowing $\mathbf{F}$, the derivative of the displacement $\vec{u}$ along direction $i$ with respect to $x_j$ is obtained via $\frac{\partial u_i}{\partial x_j}=\mathbf{F_{ij}}-\delta_{ij}$. We construct the symmetrized strain tensor $\epsilon_{ij}=\frac{1}{2}\left ( \frac{\partial u_i}{\partial x_j} + \frac{\partial u_j}{\partial x_i}\right )$ to eliminate the effect of any translational or rotational symmetry. The deviatoric strain tensor is then obtained as $\epsilon_{\mbox  {dev}}=\epsilon-d^{-1}\rm{Tr}(\epsilon)\mbox{I}$ where $d=3$ is the space dimension. We consider the second deviatoric strain invariant $J_2=\frac{1}{2}\rm{Tr}(\epsilon^2_{\rm{dev}})$ to obtain the local strain, defined as $\epsilon_d=\sqrt{J_2}$.

We divide each configuration into slabs along the three Cartesian directions $X \in \{x,y,z\}$. For a given direction $X$, we compute the average local deviatoric strain in the slab centered at position $X$ using the stroboscopic configurations at $\gamma=0$ (taken at the end of each strain cycle). The average strain is defined as
\begin{equation}
\langle \epsilon_d \rangle_X = \frac{1}{n_X} \sum_{j=1}^{n_X} \epsilon_d^{\,j},
\end{equation}
where $n_X$ is the number of particles in the slab centered at $X$, and  $\epsilon_d^{\,j}$ is the deviatoric strain of particle $j$, computed between successive stroboscopic configurations as described above. We also compute the average particle energy within each slab.

In the steady state, we measure $\langle \epsilon_d \rangle_X$ for system sizes $N=4000$ to $64000$, for two glass preparations with inherent structure energies $E_{IS}=-6.89$ and $-7.05$, and for several strain amplitudes $\gamma_{\max}$. For the largest system size considered ($N=64000$), the yield strain amplitude is $\gamma^{Y}=0.072$ for $E_{IS}=-6.89$ and $\gamma^{Y}=0.09$ for $E_{IS}=-7.05$. In Fig. \ref{fig_ed_snap_N} we present the data of $\langle \epsilon_d\rangle_{X}$ for different system sizes for $E_{IS}=-6.89$ with $\gamma_{max}=0.08$ and for $E_{IS}=-7.05$ with $\gamma_{max}=0.1$. The snapshots of the configurations coloured according to the value of $\epsilon_d$ of each particle are also presented in the respective panels. Since we apply strains $\gamma_{xz}$, the strain becomes localized within a region of the system in either the $xy$ or $yz$-plane (the latter as a consequence of periodic boundary conditions). Consequently, either $\langle \epsilon_d \rangle_{x}$ or $\langle \epsilon_d \rangle_{z}$ will exhibit a Gaussian-like form. For sufficiently large system sizes ($N \ge 16000$), one of the transverse strain profiles evolves into a clear Gaussian form as shown in Fig. \ref{fig_ed_snap_N}, indicating the formation of a shear band. 
However, for smaller systems ($N=4000$ or $N=8000$), all three profiles fluctuate around their mean values without developing a significant spatial structure. This behaviour is observed for both well-annealed and poorly annealed glasses.

\begin{figure*}[t]
\centerline{
    \includegraphics[width=.98\linewidth]{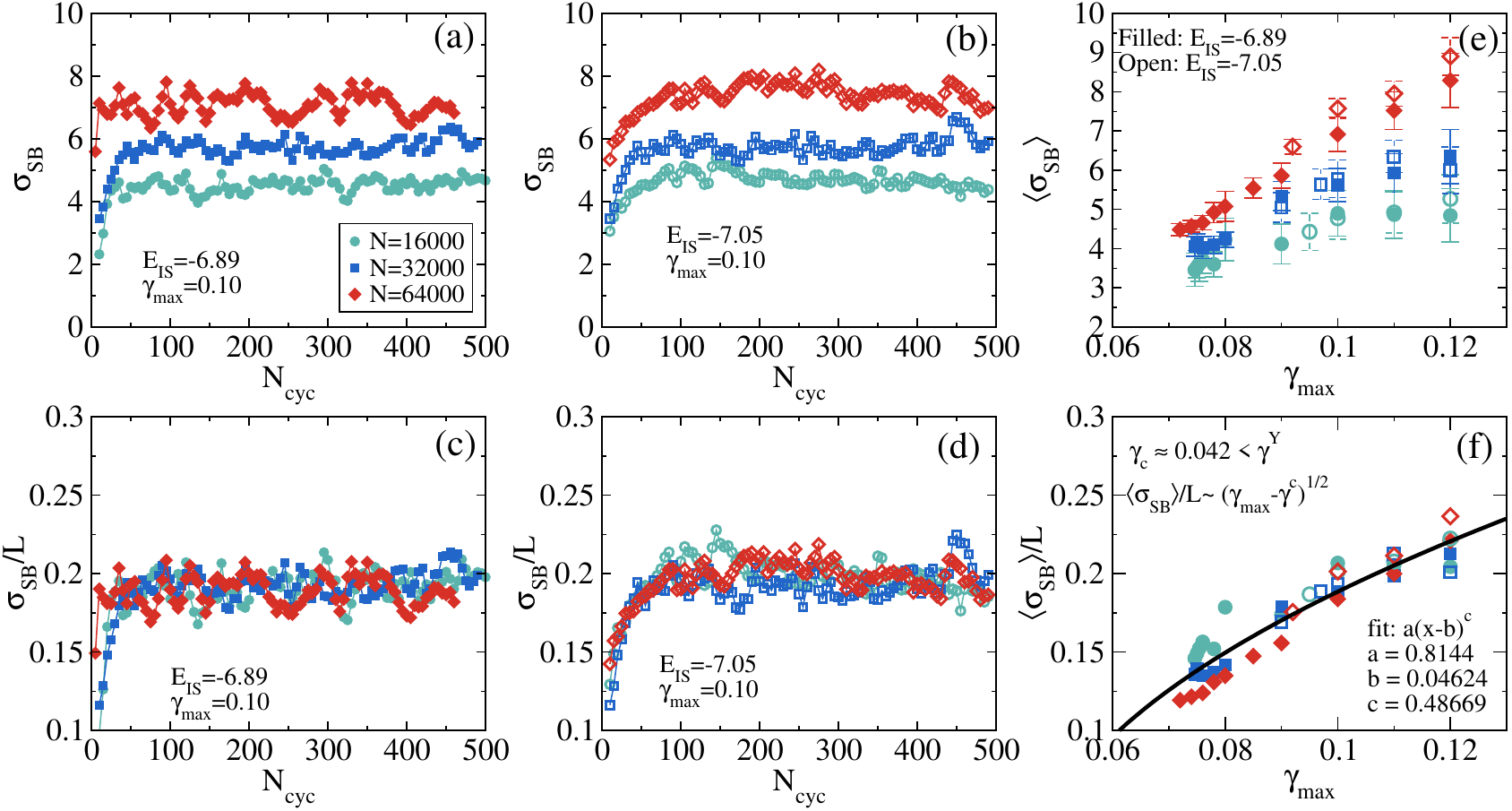}
}
    \caption{\label{fig_sigma_Lgmax} Width of the shear band against number of cycle $\ncyc$ for different system size for (a) $E_{IS}=-6.89$ and (b) $E_{IS}=-7.05$. For both cases, the strain amplitude is $\gamma_{max}=0.10$. Scaled width $\sigma_{\rm SB}/L$ against $\ncyc$ for different system sizes for (c) $E_{IS}=-6.89$ and (d) $E_{IS}-7.05$. (e) Mean shear band width averaged over several configurations in the steady state against strain amplitude $\gamma_{max}$ for different system sizes for $E_{IS}=-6.89$ and $-7.05$. (f) Scaled width (fraction of the system inside the shear band) against strain amplitude. Solid line through the data represents $\langle \sigma_{\rm SB} \rangle /L$ grows with $(\gamma_{max}-\gamma^c)^{1/2}$ with $\gamma^c< \gamma^Y$, with $\gamma^c = 0.486$. For largest system size ($N=64K$) considered here, $\gamma^Y = 0.072$ and $0.09$ for $E_{IS}=-6.89$ and $-7.05$, respectively.        }
\end{figure*}

To quantify shear-band formation, we compare the fluctuations of 
$\langle \epsilon_d \rangle_x$ and $\langle \epsilon_d \rangle_z$ 
by defining
\begin{equation}
\chi_{xz}
=
\left|
\langle (\delta \langle \epsilon_d \rangle_x)^2 \rangle
-
\langle (\delta \langle \epsilon_d \rangle_z)^2 \rangle
\right|,
\end{equation}
where the variance (mean-square fluctuation) of a quantity $Q$ is $\langle (\delta Q)^2 \rangle = \langle Q^2 \rangle - \langle Q \rangle^2.$

If the system fails without the formation of a shear band, the strain profile will be homogeneous and the quantity $\chi_{xz}$ will be vanishingly small, whereas if a shear band appears in one transverse direction, an inhomogeneous strain profile yields a finite $\chi_{xz}$. 

In Fig. \ref{fig_ed_fluc_N}(a), we show the evolution of the slab-wise strain fluctuations, $\langle (\delta \langle \epsilon_d \rangle_X)^2 \rangle$, along the three spatial directions as a function of $\ncyc$. The corresponding evolution of the energy per particle is shown in Fig. \ref{fig_ed_fluc_N}(b). The energy remains nearly constant up to the failure point, beyond which a sudden increase is observed, marking the transition to the diffusive state accompanied by the formation of a shear band. Simultaneously, a pronounced increase in $\langle (\delta \langle \epsilon_d \rangle_X)^2 \rangle$ is observed in one transverse direction, while the other directions remain nearly zero, indicating the emergence of spatial strain anisotropy in the system. In Fig. \ref{fig_ed_fluc_N}(c) and (d) we show the data of $\chi_{xz}$ for different system sizes for a range of strain amplitude $\gamma_{max}$ for poorly annealed ($E_{IS}=-6.89$) and well annealed ($E_{IS}=-7.05$) glasses, respectively. For both glasses, $\chi_{xz}$ remains almost zero for the whole range of strain amplitude for small system sizes ($N=2000$ to $8000$). However, for large system sizes $N\ge 16000$, $\chi_{xz}$ remains close to zero for small strain amplitudes, whereas it has a large finite value upon crossing the respective yield strain amplitude (which depends on both $E_{IS}$ and $N$), revealing the appearance of shear band in either of the transverse directions of applied shear strain. It is also interesting to note that for each system size there exists a maximum value of strain amplitude beyond which the width of the shear bands will be comparable to the linear extension of the system size and $\chi_{xz}$ will decrease, as seen for $N=16000$ at $\gamma_{max}=0.11$ and for $N=32000$ at $\gamma_{max}=0.12$. Such an observation is consistent with both the well-annealed and poorly annealed glasses considered here.

\begin{figure*}[t]
\centerline{
    \includegraphics[width=.98\linewidth]{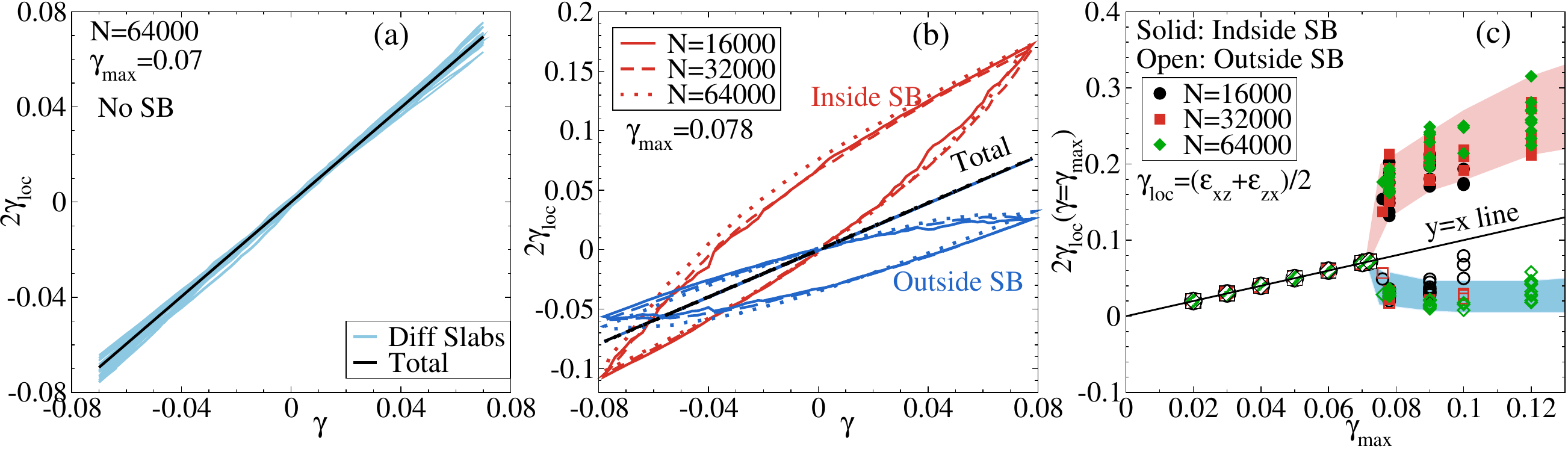}
}
    \caption{\label{fig_inout_Nscale} (a) Variation of slab averaged local strain $\gamma_{\rm{loc}}$ over a strain cycle for $\gamma_{max}=0.07$ with $N=64000$. The solid thick line shows the system-averaged value. (b) Variation of slab-averaged $\gamma_{\rm{loc}}$ against $\gamma$ after yielding, for three different system sizes for a fixed $\gamma_{max}=0.078$. (c) Local strain at $\gamma=\gamma_{max}$ against strain amplitude $\gamma_{max}$ shows strain bifurcation after yielding. Individual symbols represent the strain calculated for different strain cycles. The shaded areas represent the range of strain values obtained, and are shown as a guide to the eyes.}
\end{figure*}

\subsection{Width of shear band}

The analysis of strain fluctuations establishes the onset of shear localization and provides a quantitative criterion for identifying the formation of a shear band. Having determined the conditions under which localization occurs, we now turn to a characterization of the geometric properties of the shear band itself. In particular, we focus on the dependence of its spatial width on strain amplitude, system size, and the degree of annealing.

As shown in Fig. \ref{fig_ed_snap_N}, the spatial profile $\langle \epsilon_d \rangle_X$ is well described by a Gaussian form,
\begin{equation}
\langle \epsilon_d \rangle_X = \langle \epsilon_d \rangle_0 \exp\!\left[-\frac{(X-\langle X\rangle)^2}{2\sigma_{\rm SB}^2}\right],
\end{equation}
where $\langle X\rangle$ denotes the center of the shear band and  $\sigma_{\rm SB}$ characterizes its width. The parameter $\sigma_{\rm SB}$ therefore provides a quantitative measure of the extent of strain localization. Figures \ref{fig_sigma_Lgmax}(a) and \ref{fig_sigma_Lgmax}(b) show the evolution of $\sigma_{\rm SB}$ as a function of the number of strain cycles $\ncyc$ for different system sizes, for $E_{IS}=-6.89$ and $E_{IS}=-7.05$, respectively. For each system size, $\sigma_{\rm SB}$ exhibits an initial transient behavior before reaching a steady state in which it fluctuates around a well-defined mean value. For a fixed strain amplitude, the steady-state mean of $\sigma_{\rm SB}$ increases systematically with increasing system size, indicating that the absolute width of the shear band grows with system size. To investigate the finite-size effects, we consider the scaled quantity $\sigma_{\rm SB}/L$, where $L$ is the linear dimension of the system. This ratio represents the fraction of the system occupied by the shear band. The evolution of $\sigma_{\rm SB}/L$ with $\ncyc$ is shown in Figs. \ref{fig_sigma_Lgmax}(c) and \ref{fig_sigma_Lgmax}(d) for $E_{IS}=-6.89$ and $E_{IS}=-7.05$, respectively. Remarkably, for all system sizes, the curves collapse onto one another within numerical fluctuations, indicating that the fraction of the system participating in shear localization is essentially independent of system size.

In Fig. \ref{fig_sigma_Lgmax}(e) we present the steady-state average shear-band width $\langle \sigma_{\rm SB} \rangle$, computed from multiple stroboscopic configurations, as a function of strain amplitude for different system sizes and for initial energies $E_{IS}=-6.89$ and $-7.05$. Consistent with earlier observations \cite{parmarPRX2019}, the shear-band width increases monotonically with strain amplitude for both glasses, with no qualitative difference between the two degrees of annealing considered.

To investigate the finite-size effects, we show in Fig. \ref{fig_sigma_Lgmax}(f) that the scaled width $\langle \sigma_{\rm SB} \rangle/L$ as a function of strain amplitude for different system sizes. The collapse of the data for different system sizes demonstrates that the fraction of the system occupied by the shear band remains independent of $L$ once localization is established. Moreover, this fraction increases systematically with increasing strain amplitude, indicating that stronger driving recruits a larger portion of the material into the localized region.

The observation that the scaled shear-band width $\langle \sigma_{\rm SB} \rangle/L$ is independent of system size does not contradict the existence of a minimum system size required for shear-band formation. The invariance of $\langle \sigma_{\rm SB} \rangle/L$ characterizes the geometry of the shear band only after a stable localized state has formed. For smaller systems, elastic interactions apparently prevent a spatial separation into rejuvenated (shear-banded) and annealed (non-shear-banded) regions. Only when the system size exceeds a critical value can a persistent shear band be sustained, after which the fraction of material involved in the shear band is fixed by the imposed strain amplitude rather than by the system size.

\begin{figure*}[t]
\centerline{
\includegraphics[width=.9\linewidth]{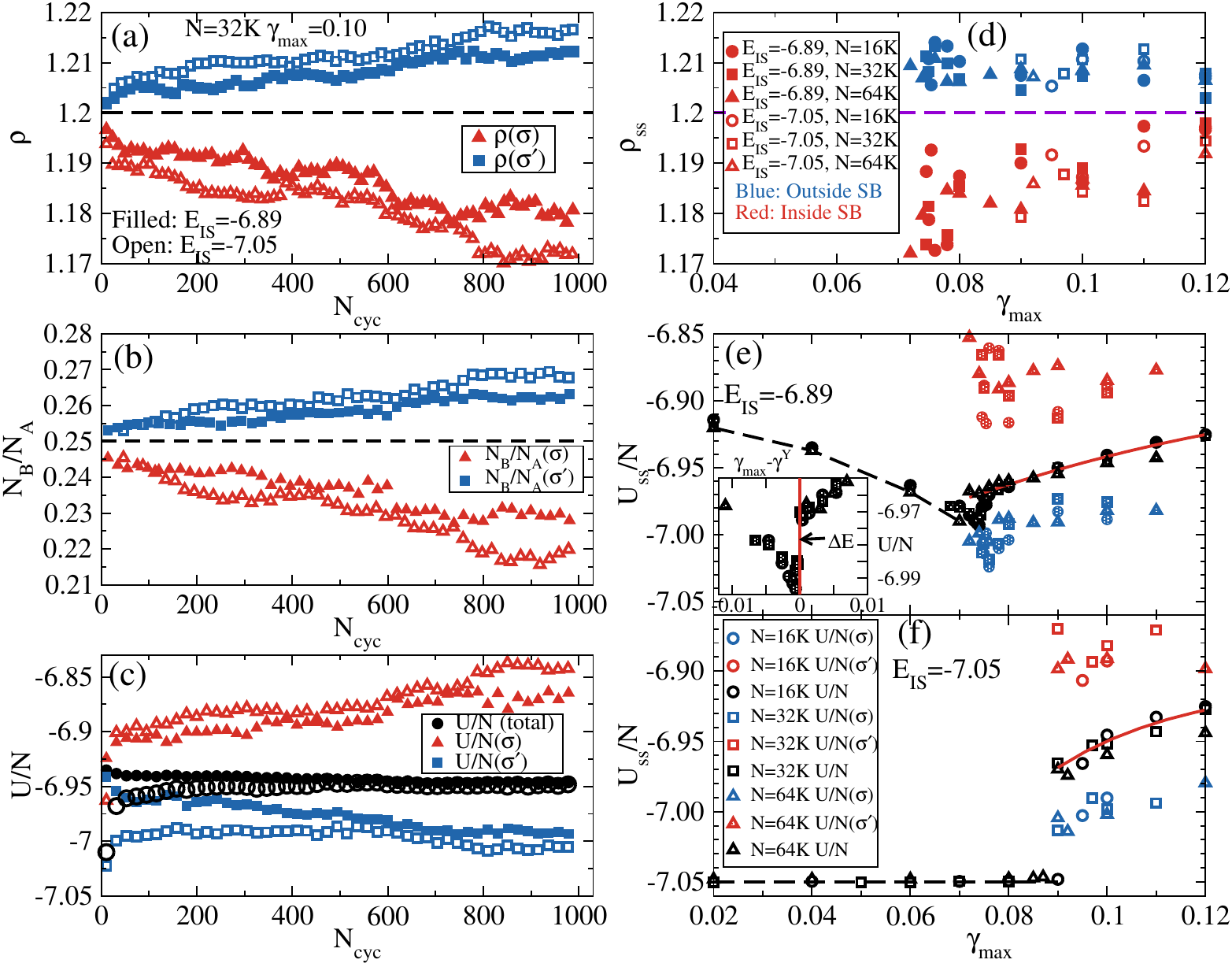}
}
    \caption{\label{fig_energy_inoutSB} (a) Variation of local density inside and outside the shear band with strain cycle. (b) Ratio of small (B) to large (A) particle numbers inside and outside the shear band against strain cycle. (c) Evolution of energy per particle of the total system ($U/N$), inside the shear band ($U/N(\sigma)$) and outside the shear band ($U/N(\sigma^\prime)$) as a function of strain cycle. (d) Asymptotic value of density $\rho_{ss}$ in the steady state inside and outside the shear band against strain amplitude for different system sizes $N=16000,32000,64000$  and degrees of annealing ($E_{IS}=-6.89$ and $E_{IS}=-7.05$). Asymptotic energy of the total system ($U/N$), inside the shear band ($U/N(\sigma)$) and outside the shear band ($U/N(\sigma^\prime)$) against strain amplitude $\gamma_{max}$ for different system sizes $N=16000,32000,64000$ for $E_{IS}=-6.89$ (e) and $E_{IS}=-7.05$ (f). Inset (e) shows the energy jump at the yielding point. Lines through the data points are guides to the eyes. 
    }
\end{figure*}

\subsection{Strain bifurcation: system size dependence}

Next, we show that the local strain response undergoes a clear bifurcation across the yielding transition. We compute the best-fit local strain between the reference configuration at zero strain and the deformed configuration at strain $\gamma$ by minimizing the non-affine displacement field $D^2_{min}$ \cite{falkpre98}. This approach is more efficient than that described in Sec. \ref{locstrainSaleroRobbins} and is computationally more efficient, as it does not involve performing a tessellation. The resulting local strain tensor, $\epsilon_{\alpha\beta}$ computed for each particle $i$, is given by,
\begin{align}
   \epsilon_{\alpha\beta}&=\sum_\mu X_{\alpha\mu} Y_{\mu\beta}^{-1} - \delta_{\alpha\beta},
\end{align}
where
    \begin{align}
X_{\alpha\beta} &= \sum_j \Delta r_j^\alpha(\gamma)\,\Delta r_j^\beta(0), \\
Y_{\alpha\beta} &= \sum_j \Delta r_j^\alpha(0)\,\Delta r_j^\beta(0).
\end{align}
and the relative position vectors  with respect to particle $i$ defined as $\Delta r_j^\alpha(\gamma) = r_j^\alpha(\gamma) - r_i^\alpha(\gamma)$. The indices $\alpha$ and $\beta$ denote spatial coordinates, and the index $j$ runs over the \textit{neighbour} atoms of the reference atom $i$ \cite{MaityNatPhys2026}, defined to be withing the pairwise interaction cutoff $r_{c,\alpha \beta}$.

Then we construct the deviatoric local strain as 
\begin{align}    \gamma_{\rm{loc}}=\frac{\epsilon_{xz}+\epsilon_{zx}}{2}. 
\end{align}
For strain amplitudes below yielding, the local strain closely follows the imposed global strain (note that due to imposed symmetrization, $\gamma_{\rm{loc}}$ will be reduced by a factor of $2$, so one should look at $2\gamma_{\rm{loc}}$), indicating a spatially homogeneous response. As shown in Fig. \ref{fig_inout_Nscale}(a), the slab-averaged local strain fluctuates around the global value. Above yielding, however, the local strain separates into two distinct branches corresponding to regions inside and outside the shear band \ref{fig_inout_Nscale}(b). The loop-like structure persists over successive deformation cycles and is observed across the different system sizes investigated. Notably, the strain values associated with the two branches show little variation with system size. This behaviour is consistent with the observation that the fraction of the system occupied by the shear band remains approximately independent of system size, so that the local deformation within and outside the band is not affected by increasing system size once localization is established. With increasing strain amplitude, the separation between the two branches grows, reflecting an increase in both the shear band width and the magnitude of local strain within the shear band across all system sizes as shown in Fig. \ref{fig_inout_Nscale}(c).

\begin{figure*}[t]
\centerline{
\includegraphics[width=.8\linewidth]{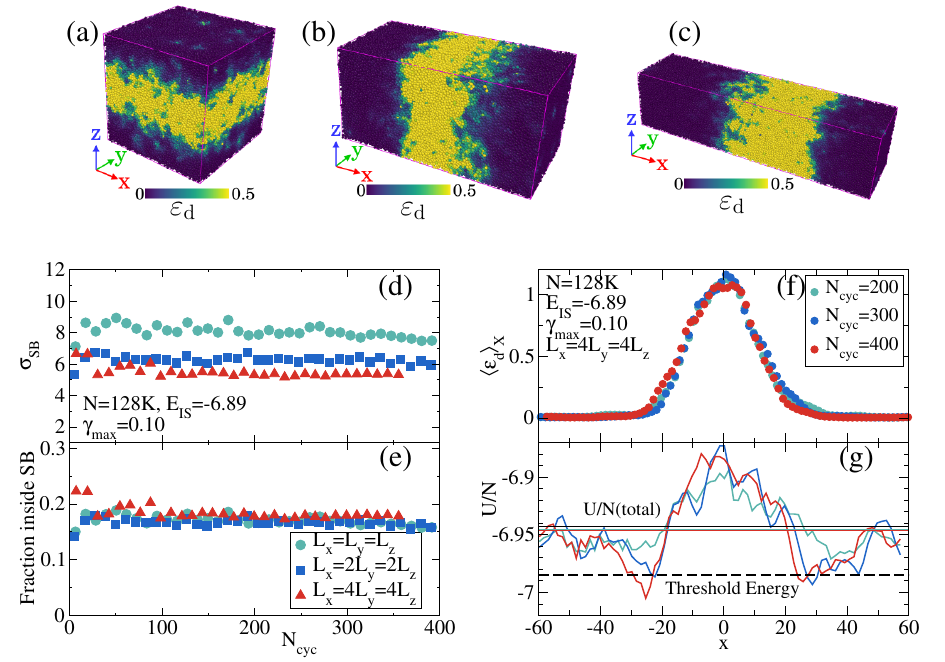}
}
    \caption{\label{fig_rectangle} Snapshots of the system with colour code for particles according to the local strain between two consecutive stroboscopic configurations, for three different system geometries: (a) $L_x=L_y=L_z$, (b) $L_x=2L_y=2L_z$, and (c) $L_x=4L_y=4L_z$ for fixed $N=128000$. (d) Evolution of shear band width $\sigma_{\rm SB}$ with shear cycle $\ncyc$. (e) Fraction of the system inside the shear band as a function of $N_{{cyc}}$. (f) Slab-averaged strain profile $\langle \epsilon_d \rangle_X$ as a function of slab coordinate shown for different values of $\ncyc$. (g) Slab-averaged potential energy per particle, $U/N$, as a function of slab coordinate shown for different values of $\ncyc$. The dashed horizontal line indicates the threshold energy $-6.985$ \cite{BhaumikPNAS21}, and solid horizontal lines indicate energy per particle averaged over the total system. All data correspond to a system with $N=128000$, inherent structure energy $E_{\mathrm{IS}}=-6.89$, and strain amplitude $\gamma_{\max}=0.10$. }
\end{figure*}

\subsection{Variation of energy and density}
In Figure \ref{fig_energy_inoutSB} we show the evolution, with the number of cycles,  of structure and energy during cyclic shear in a system of $N=32000$ particles at $\gamma_{max}=0.10$, comparing regions inside and outside the shear band for two different degrees of annealing ($E_{IS}=-6.89$ and $-7.05$). As shown in Fig. \ref{fig_energy_inoutSB}(a), the density inside the shear band systematically decreases with cycle number, indicating dilation and structural softening, while the density outside the band increases, indicating progressive annealing or densification of the material. Both densities, however, eventually approach asymptotic steady-state values at large cycle numbers. Approximate estimates of the steady-state values are obtained by considering averages over the last $100$ cycles, which leads to somewhat noisy estimates. Further, such estimates are also poorer for $\gamma_{max}$ values close to the yielding point, which require larger cycles to reach steady states \cite{MaityNatPhys2026}. In Fig.  \ref{fig_energy_inoutSB}(d) we show the steady-state number density inside and outside the shear band for different system sizes. A similar contrast is observed in the local composition as depicted in \ref{fig_energy_inoutSB}(b). The fraction of large particles increases within the shear band over cycles, whereas smaller particles are relatively enriched outside, confirming a clear compositional segregation driven by strain localization, in agreement with the experimental study of metallic glasses \cite{Luzgin2021ScRep}. The steady-state composition values exhibit similar behavior as the density (as shown in \ref{fig_energy_inoutSB}(d)), which we do not report here. In Fig. \ref{fig_energy_inoutSB}(c) we show the evolution of energy with the strain cycle. In Fig. \ref{fig_energy_inoutSB}(e,f), we show the variation of steady-state energy that is computed inside the shear band and outside. We observe that the potential energy inside the shear band rises to the value that corresponds to the top of the energy landscape, whereas outside energy approaches toward a common “threshold” value (discussed in \cite{BhaumikPNAS21}), independent of the initial degree of annealing. Results indicate a universal steady-state behavior governed by the imposed deformation rather than the glass preparation history. These intriguing results, initially reported in \cite{parmarPRX2019} remain to be supported by more rigorous data and properly rationalized. 

\subsection{Role of geometry}

We next investigate the robustness of strain localization with respect to system geometry. We perform simulations for rectangular boxes while keeping the total number of particles fixed at $N=128000$. In addition to the cubic system with $L_x=L_y=L_z$, we consider two anisotropic geometries, with $L_x=2L_y=2L_z$ and $L_x=4L_y=4L_z$. Snapshots of the system for these three geometries are shown in Fig.s \ref{fig_rectangle}(a--c), where particles are color-coded according to their local strain calculated between two consecutive stroboscopic configurations. The snapshots illustrate the formation of a localized shear band in all geometries. The evolution of the shear-band width $\sigma_{\rm SB}$ with the number of shear cycles $\ncyc$ is shown in Fig. \ref{fig_rectangle}(d). Despite the change in system shape, we observe the initial growth and eventual saturation of $\sigma_{\rm SB}$ for all geometries, with the shear band width scaling with the linear dimension along the $z$ axis. Correspondingly, Fig. \ref{fig_rectangle}(e) shows the fraction of the volume inside the shear band as a function of $\ncyc$, which remains essentially unchanged across different box shapes.

To further characterize the spatial heterogeneity associated with shear localization, we examine slab-averaged quantities along the shear-gradient direction. Fig. \ref{fig_rectangle}(f) shows the slab-averaged strain profile, $\langle \epsilon_d \rangle_X$, as a function of position $X$ for different values of $\ncyc$, for the case $L_x=4L_y=4L_z$, demonstrating enhanced strain within the shear-band region. The corresponding slab-averaged potential energy per particle, $U/N$, as a function of $x$ is presented in Fig. \ref{fig_rectangle}(g). Annealing behavior outside the shear band is most prominent in an interfacial region between the shear band and the surrounding material, where the slab-averaged potential energy is around the threshold value discussed in \cite{BhaumikPNAS21}, but a satisfactory interpretation of the significance of the threshold energy remains as an interesting, open question.

\section{Discussion and Conclusions}

We have carried out a systematic finite-size study of strain localization in cyclically deformed glasses, comparing poorly and well-annealed glasses over a wide range of system sizes and geometries. Our results show that shear-banding emerges above a yield strain amplitude for sufficiently large systems ($N\ge 16000$), and that the band width $\sigma_{\rm SB}$ grows with system size. Remarkably, however, the fraction of particles (or linear fraction $\sigma_{\rm SB}/L$, where $L$ is the linear dimension of the cubic box) remains constant. This observation is valid for both degrees of annealing, implying that the mechanism of strain localization is a robust, preparation-independent property. In view of the results discussed in the literature for metallic glasses \cite{Zhang2006}, although our observation is initially surprising, as discussed earlier, our results may indeed be consistent with experimental results upon suitable interpretation \cite{PanActaMat2011,Miracle2011}. However, simulation results are necessarily restricted to much smaller length scales, which can potentially lead to behaviour that is inconsistent with that seen experimentally on larger scales. On the other hand, although our results are consistent with the expected scenario in inhomogeneous flows \cite{Cates1990,Cates2006,Olmsted2008,Divoux2016} as discussed in the context of soft matter rheology, it is not clear why the same considerations should apply to the athermal glasses we study.  


Our observation that the shear-band width increases proportionally with the linear dimension of the system is also consistent with recent investigations addressing a nonlinear soft-mode instability leading to shear banding \cite{kumarPNAS2026,fu2026shearbandingamorphoussolids}. However, this theory has been developed for uniform shear and the first major plastic drop at yielding. Extending this framework to cyclic shear, in addition to further validation for uniform shear, would be an interesting direction for future work.

Energetically and structurally, the glasses we simulate separate into two distinct regions. Inside the shear band the local density decreases, the fraction of large particles increases, and the potential energy rises to values corresponding to the top of the energy landscape. Outside the band, the behavior is subtler and spatially heterogeneous: near the band interface, the material shows annealing behavior which approaches slightly higher energies farther away. The role of the number of cycles to reach steady-state values needs to be better analyzed, but the results indicate that the region outside the shear bands approaches a common threshold energy tied to the dynamical crossover both for poorly annealed and well-annealed glasses.

Finally, by simulating strongly anisotropic rectangular boxes at fixed total volume (one linear dimension 2× and 4× the others), we demonstrate that the invariant shear-band fraction across system sizes is not a consequence of cubic geometry: the same fraction is recovered in elongated domains. 
However, we now observe an interesting phenomenon. Enhanced annealing, or lowering of the energy, is observed in the immediate vicinity of the shear bands. Such annealing appears to be related to the compositional heterogeneity, leading to an increase in the smaller particles outside the shear band. Whether the observed non-monotonic variation of energy is intimately related to the compositional segregation, and what its wider role may be needs to be investigated further. 

Together, these findings point to a universal, geometry-robust picture of cyclic-shear localization in amorphous solids: shear bands act as localized high-energy, low-density regions, where strain is localized, and the width of the shear bands scales linearly with the system size. Further work is needed to establish the origins of the observed scaling, its range of applicability, and its implications for our understanding of the phenomenon of yielding in glasses and other amorphous solids. 


\section*{Acknowledgements}  We thank  Mark D. Ediger, Itamar Procaccia, Michael E. Cates, Kirsten Martens, Suzanne Fielding, Animesh Pandey, Pushkar Khandare, and Swarnendu Maity for useful discussions. We acknowledge the National Supercomputing Mission facility (Param Yukti) at the Jawaharlal Nehru Centre for Advanced Scientific Research for computational resources. S.S. acknowledges support from the Science and Engineering Research Board (Anusandhan National Research Foundation) (India) through the JC Bose Fellowship (Grant No. JBR/2020/000015) and a grant under Scientific and Useful Profound Research Advancement (SUPRA) (Grant No. SPR/2021/000382).

\bibliographystyle{apsrev4-1} 
\bibliography{ref}

\begin{thebibliography}{68}%
\makeatletter
\providecommand \@ifxundefined [1]{%
 \@ifx{#1\undefined}
}%
\providecommand \@ifnum [1]{%
 \ifnum #1\expandafter \@firstoftwo
 \else \expandafter \@secondoftwo
 \fi
}%
\providecommand \@ifx [1]{%
 \ifx #1\expandafter \@firstoftwo
 \else \expandafter \@secondoftwo
 \fi
}%
\providecommand \natexlab [1]{#1}%
\providecommand \enquote  [1]{``#1''}%
\providecommand \bibnamefont  [1]{#1}%
\providecommand \bibfnamefont [1]{#1}%
\providecommand \citenamefont [1]{#1}%
\providecommand \href@noop [0]{\@secondoftwo}%
\providecommand \href [0]{\begingroup \@sanitize@url \@href}%
\providecommand \@href[1]{\@@startlink{#1}\@@href}%
\providecommand \@@href[1]{\endgroup#1\@@endlink}%
\providecommand \@sanitize@url [0]{\catcode `\\12\catcode `\$12\catcode
  `\&12\catcode `\#12\catcode `\^12\catcode `\_12\catcode `\%12\relax}%
\providecommand \@@startlink[1]{}%
\providecommand \@@endlink[0]{}%
\providecommand \url  [0]{\begingroup\@sanitize@url \@url }%
\providecommand \@url [1]{\endgroup\@href {#1}{\urlprefix }}%
\providecommand \urlprefix  [0]{URL }%
\providecommand \Eprint [0]{\href }%
\providecommand \doibase [0]{http://dx.doi.org/}%
\providecommand \selectlanguage [0]{\@gobble}%
\providecommand \bibinfo  [0]{\@secondoftwo}%
\providecommand \bibfield  [0]{\@secondoftwo}%
\providecommand \translation [1]{[#1]}%
\providecommand \BibitemOpen [0]{}%
\providecommand \bibitemStop [0]{}%
\providecommand \bibitemNoStop [0]{.\EOS\space}%
\providecommand \EOS [0]{\spacefactor3000\relax}%
\providecommand \BibitemShut  [1]{\csname bibitem#1\endcsname}%
\let\auto@bib@innerbib\@empty
\bibitem [{\citenamefont {Bonn}\ \emph {et~al.}(2017)\citenamefont {Bonn},
  \citenamefont {Denn}, \citenamefont {Berthier}, \citenamefont {Divoux},\ and\
  \citenamefont {Manneville}}]{Bonn2017c}%
  \BibitemOpen
  \bibfield  {author} {\bibinfo {author} {\bibfnamefont {D.}~\bibnamefont
  {Bonn}}, \bibinfo {author} {\bibfnamefont {M.~M.}\ \bibnamefont {Denn}},
  \bibinfo {author} {\bibfnamefont {L.}~\bibnamefont {Berthier}}, \bibinfo
  {author} {\bibfnamefont {T.}~\bibnamefont {Divoux}}, \ and\ \bibinfo {author}
  {\bibfnamefont {S.}~\bibnamefont {Manneville}},\ }\href@noop {} {\bibfield
  {journal} {\bibinfo  {journal} {Reviews of Modern Physics}\ }\textbf
  {\bibinfo {volume} {89}},\ \bibinfo {pages} {035005} (\bibinfo {year}
  {2017})}\BibitemShut {NoStop}%
\bibitem [{\citenamefont {Nicolas}\ \emph {et~al.}(2018)\citenamefont
  {Nicolas}, \citenamefont {Ferrero}, \citenamefont {Martens},\ and\
  \citenamefont {Barrat}}]{nicolas2018}%
  \BibitemOpen
  \bibfield  {author} {\bibinfo {author} {\bibfnamefont {A.}~\bibnamefont
  {Nicolas}}, \bibinfo {author} {\bibfnamefont {E.~E.}\ \bibnamefont
  {Ferrero}}, \bibinfo {author} {\bibfnamefont {K.}~\bibnamefont {Martens}}, \
  and\ \bibinfo {author} {\bibfnamefont {J.-L.}\ \bibnamefont {Barrat}},\
  }\href@noop {} {\bibfield  {journal} {\bibinfo  {journal} {Reviews of Modern
  Physics}\ }\textbf {\bibinfo {volume} {90}},\ \bibinfo {pages} {045006}
  (\bibinfo {year} {2018})}\BibitemShut {NoStop}%
\bibitem [{\citenamefont {Parmar}\ and\ \citenamefont
  {Sastry}(2019)}]{Parmerminireview}%
  \BibitemOpen
  \bibfield  {author} {\bibinfo {author} {\bibfnamefont {A.~D.~S.}\
  \bibnamefont {Parmar}}\ and\ \bibinfo {author} {\bibfnamefont
  {S.}~\bibnamefont {Sastry}},\ }\enquote {\bibinfo {title} {Mechanical
  behaviour of glasses and amorphous materials},}\ in\ \href {\doibase
  10.1142/9789811211331_0021} {\emph {\bibinfo {booktitle} {Advances in the
  Chemistry and Physics of Materials}}}\ (\bibinfo  {publisher} {World
  Scientific},\ \bibinfo {address} {Singapore},\ \bibinfo {year} {2019})\
  Chap.~\bibinfo {chapter} {21}, pp.\ \bibinfo {pages} {503--527}\BibitemShut
  {NoStop}%
\bibitem [{\citenamefont {Schuh}\ \emph {et~al.}(2007)\citenamefont {Schuh},
  \citenamefont {Hufnagel},\ and\ \citenamefont {Ramamurty}}]{ramamurty}%
  \BibitemOpen
  \bibfield  {author} {\bibinfo {author} {\bibfnamefont {C.~A.}\ \bibnamefont
  {Schuh}}, \bibinfo {author} {\bibfnamefont {T.~C.}\ \bibnamefont {Hufnagel}},
  \ and\ \bibinfo {author} {\bibfnamefont {U.}~\bibnamefont {Ramamurty}},\
  }\href@noop {} {\bibfield  {journal} {\bibinfo  {journal} {Acta Materialia}\
  }\textbf {\bibinfo {volume} {55}},\ \bibinfo {pages} {4067} (\bibinfo {year}
  {2007})}\BibitemShut {NoStop}%
\bibitem [{\citenamefont {Schall}\ and\ \citenamefont {van
  Hecke}(2010)}]{SchallHecke2010}%
  \BibitemOpen
  \bibfield  {author} {\bibinfo {author} {\bibfnamefont {P.}~\bibnamefont
  {Schall}}\ and\ \bibinfo {author} {\bibfnamefont {M.}~\bibnamefont {van
  Hecke}},\ }\href {\doibase
  https://doi.org/10.1146/annurev-fluid-121108-145544} {\bibfield  {journal}
  {\bibinfo  {journal} {Annual Review of Fluid Mechanics}\ }\textbf {\bibinfo
  {volume} {42}},\ \bibinfo {pages} {67} (\bibinfo {year} {2010})}\BibitemShut
  {NoStop}%
\bibitem [{\citenamefont {Berthier}\ \emph {et~al.}(2025)\citenamefont
  {Berthier}, \citenamefont {Biroli}, \citenamefont {Manning},\ and\
  \citenamefont {Zamponi}}]{berthierNatRevMat2025}%
  \BibitemOpen
  \bibfield  {author} {\bibinfo {author} {\bibfnamefont {L.}~\bibnamefont
  {Berthier}}, \bibinfo {author} {\bibfnamefont {G.}~\bibnamefont {Biroli}},
  \bibinfo {author} {\bibfnamefont {L.}~\bibnamefont {Manning}}, \ and\
  \bibinfo {author} {\bibfnamefont {F.}~\bibnamefont {Zamponi}},\ }\href
  {\doibase 10.1038/s42254-025-00833-5} {\bibfield  {journal} {\bibinfo
  {journal} {Nature Reviews Physics}\ }\textbf {\bibinfo {volume} {7}},\
  \bibinfo {pages} {313} (\bibinfo {year} {2025})}\BibitemShut {NoStop}%
\bibitem [{\citenamefont {Lauridsen}\ \emph {et~al.}(2002)\citenamefont
  {Lauridsen}, \citenamefont {Twardos},\ and\ \citenamefont
  {Dennin}}]{lauridsenprl02}%
  \BibitemOpen
  \bibfield  {author} {\bibinfo {author} {\bibfnamefont {J.}~\bibnamefont
  {Lauridsen}}, \bibinfo {author} {\bibfnamefont {M.}~\bibnamefont {Twardos}},
  \ and\ \bibinfo {author} {\bibfnamefont {M.}~\bibnamefont {Dennin}},\ }\href
  {\doibase 10.1103/PhysRevLett.89.098303} {\bibfield  {journal} {\bibinfo
  {journal} {Phys. Rev. Lett.}\ }\textbf {\bibinfo {volume} {89}},\ \bibinfo
  {pages} {098303} (\bibinfo {year} {2002})}\BibitemShut {NoStop}%
\bibitem [{\citenamefont {B\'ecu}\ \emph {et~al.}(2006)\citenamefont {B\'ecu},
  \citenamefont {Manneville},\ and\ \citenamefont {Colin}}]{becuprl06}%
  \BibitemOpen
  \bibfield  {author} {\bibinfo {author} {\bibfnamefont {L.}~\bibnamefont
  {B\'ecu}}, \bibinfo {author} {\bibfnamefont {S.}~\bibnamefont {Manneville}},
  \ and\ \bibinfo {author} {\bibfnamefont {A.}~\bibnamefont {Colin}},\ }\href
  {\doibase 10.1103/PhysRevLett.96.138302} {\bibfield  {journal} {\bibinfo
  {journal} {Phys. Rev. Lett.}\ }\textbf {\bibinfo {volume} {96}},\ \bibinfo
  {pages} {138302} (\bibinfo {year} {2006})}\BibitemShut {NoStop}%
\bibitem [{\citenamefont {Schall}\ \emph {et~al.}(2007)\citenamefont {Schall},
  \citenamefont {Weitz},\ and\ \citenamefont {Spaepen}}]{schallsci07}%
  \BibitemOpen
  \bibfield  {author} {\bibinfo {author} {\bibfnamefont {P.}~\bibnamefont
  {Schall}}, \bibinfo {author} {\bibfnamefont {D.~A.}\ \bibnamefont {Weitz}}, \
  and\ \bibinfo {author} {\bibfnamefont {F.}~\bibnamefont {Spaepen}},\ }\href
  {\doibase 10.1126/science.1149308} {\bibfield  {journal} {\bibinfo  {journal}
  {Science}\ }\textbf {\bibinfo {volume} {318}},\ \bibinfo {pages} {1895}
  (\bibinfo {year} {2007})}\BibitemShut {NoStop}%
\bibitem [{\citenamefont {Zhang}\ and\ \citenamefont
  {Greer}(2006)}]{Zhang2006}%
  \BibitemOpen
  \bibfield  {author} {\bibinfo {author} {\bibfnamefont {Y.}~\bibnamefont
  {Zhang}}\ and\ \bibinfo {author} {\bibfnamefont {A.~L.}\ \bibnamefont
  {Greer}},\ }\href {\doibase 10.1063/1.2336598} {\bibfield  {journal}
  {\bibinfo  {journal} {Applied Physics Letters}\ }\textbf {\bibinfo {volume}
  {89}},\ \bibinfo {pages} {071907} (\bibinfo {year} {2006})}\BibitemShut
  {NoStop}%
\bibitem [{\citenamefont {Shi}\ and\ \citenamefont {Falk}(2007)}]{shiam2007}%
  \BibitemOpen
  \bibfield  {author} {\bibinfo {author} {\bibfnamefont {Y.}~\bibnamefont
  {Shi}}\ and\ \bibinfo {author} {\bibfnamefont {M.~L.}\ \bibnamefont {Falk}},\
  }\href {\doibase https://doi.org/10.1016/j.actamat.2007.03.029} {\bibfield
  {journal} {\bibinfo  {journal} {Acta Materialia}\ }\textbf {\bibinfo {volume}
  {55}},\ \bibinfo {pages} {4317 } (\bibinfo {year} {2007})}\BibitemShut
  {NoStop}%
\bibitem [{\citenamefont {Greer}\ \emph {et~al.}(2013)\citenamefont {Greer},
  \citenamefont {Cheng},\ and\ \citenamefont {Ma}}]{GREER2013MatScRep}%
  \BibitemOpen
  \bibfield  {author} {\bibinfo {author} {\bibfnamefont {A.}~\bibnamefont
  {Greer}}, \bibinfo {author} {\bibfnamefont {Y.}~\bibnamefont {Cheng}}, \ and\
  \bibinfo {author} {\bibfnamefont {E.}~\bibnamefont {Ma}},\ }\href {\doibase
  https://doi.org/10.1016/j.mser.2013.04.001} {\bibfield  {journal} {\bibinfo
  {journal} {Materials Science and Engineering: R: Reports}\ }\textbf {\bibinfo
  {volume} {74}},\ \bibinfo {pages} {71} (\bibinfo {year} {2013})}\BibitemShut
  {NoStop}%
\bibitem [{\citenamefont {Hufnagel}\ \emph {et~al.}(2016)\citenamefont
  {Hufnagel}, \citenamefont {Schuh},\ and\ \citenamefont
  {Falk}}]{hufnagelacmt16}%
  \BibitemOpen
  \bibfield  {author} {\bibinfo {author} {\bibfnamefont {T.~C.}\ \bibnamefont
  {Hufnagel}}, \bibinfo {author} {\bibfnamefont {C.~A.}\ \bibnamefont {Schuh}},
  \ and\ \bibinfo {author} {\bibfnamefont {M.~L.}\ \bibnamefont {Falk}},\
  }\href {\doibase https://doi.org/10.1016/j.actamat.2016.01.049} {\bibfield
  {journal} {\bibinfo  {journal} {Acta Materialia}\ }\textbf {\bibinfo {volume}
  {109}},\ \bibinfo {pages} {375 } (\bibinfo {year} {2016})}\BibitemShut
  {NoStop}%
\bibitem [{\citenamefont {Guin}\ and\ \citenamefont
  {Wiederhorn}(2004)}]{guinprl04}%
  \BibitemOpen
  \bibfield  {author} {\bibinfo {author} {\bibfnamefont {J.-P.}\ \bibnamefont
  {Guin}}\ and\ \bibinfo {author} {\bibfnamefont {S.~M.}\ \bibnamefont
  {Wiederhorn}},\ }\href {\doibase 10.1103/PhysRevLett.92.215502} {\bibfield
  {journal} {\bibinfo  {journal} {Phys. Rev. Lett.}\ }\textbf {\bibinfo
  {volume} {92}},\ \bibinfo {pages} {215502} (\bibinfo {year}
  {2004})}\BibitemShut {NoStop}%
\bibitem [{\citenamefont {Pan}\ \emph {et~al.}(2020)\citenamefont {Pan},
  \citenamefont {Ivanov}, \citenamefont {Zhou}, \citenamefont {Li},\ and\
  \citenamefont {Greer}}]{PanNature2020}%
  \BibitemOpen
  \bibfield  {author} {\bibinfo {author} {\bibfnamefont {J.}~\bibnamefont
  {Pan}}, \bibinfo {author} {\bibfnamefont {Y.~P.}\ \bibnamefont {Ivanov}},
  \bibinfo {author} {\bibfnamefont {W.~H.}\ \bibnamefont {Zhou}}, \bibinfo
  {author} {\bibfnamefont {Y.}~\bibnamefont {Li}}, \ and\ \bibinfo {author}
  {\bibfnamefont {A.~L.}\ \bibnamefont {Greer}},\ }\href {\doibase
  10.1038/s41586-020-2016-3} {\bibfield  {journal} {\bibinfo  {journal}
  {Nature}\ }\textbf {\bibinfo {volume} {578}},\ \bibinfo {pages} {559}
  (\bibinfo {year} {2020})}\BibitemShut {NoStop}%
\bibitem [{\citenamefont {Chester}\ and\ \citenamefont
  {Chester}(1998)}]{chestertec1998}%
  \BibitemOpen
  \bibfield  {author} {\bibinfo {author} {\bibfnamefont {F.~M.}\ \bibnamefont
  {Chester}}\ and\ \bibinfo {author} {\bibfnamefont {J.~S.}\ \bibnamefont
  {Chester}},\ }\href {\doibase https://doi.org/10.1016/S0040-1951(98)00121-8}
  {\bibfield  {journal} {\bibinfo  {journal} {Tectonophysics}\ }\textbf
  {\bibinfo {volume} {295}},\ \bibinfo {pages} {199 } (\bibinfo {year}
  {1998})}\BibitemShut {NoStop}%
\bibitem [{\citenamefont {Yang}\ and\ \citenamefont {Dai}(2021)}]{YangPRM21}%
  \BibitemOpen
  \bibfield  {author} {\bibinfo {author} {\bibfnamefont {Z.-Y.}\ \bibnamefont
  {Yang}}\ and\ \bibinfo {author} {\bibfnamefont {L.-H.}\ \bibnamefont {Dai}},\
  }\href {\doibase 10.1103/PhysRevMaterials.5.123602} {\bibfield  {journal}
  {\bibinfo  {journal} {Phys. Rev. Mater.}\ }\textbf {\bibinfo {volume} {5}},\
  \bibinfo {pages} {123602} (\bibinfo {year} {2021})}\BibitemShut {NoStop}%
\bibitem [{\citenamefont {Fan}\ \emph {et~al.}(2022)\citenamefont {Fan},
  \citenamefont {Ma},\ and\ \citenamefont {Falk}}]{FanPRM22}%
  \BibitemOpen
  \bibfield  {author} {\bibinfo {author} {\bibfnamefont {Z.}~\bibnamefont
  {Fan}}, \bibinfo {author} {\bibfnamefont {E.}~\bibnamefont {Ma}}, \ and\
  \bibinfo {author} {\bibfnamefont {M.~L.}\ \bibnamefont {Falk}},\ }\href
  {\doibase 10.1103/PhysRevMaterials.6.065602} {\bibfield  {journal} {\bibinfo
  {journal} {Phys. Rev. Mater.}\ }\textbf {\bibinfo {volume} {6}},\ \bibinfo
  {pages} {065602} (\bibinfo {year} {2022})}\BibitemShut {NoStop}%
\bibitem [{\citenamefont {Uhl}\ \emph {et~al.}(2015)\citenamefont {Uhl},
  \citenamefont {Pathak}, \citenamefont {Schorlemmer}, \citenamefont {Liu},
  \citenamefont {Swindeman}, \citenamefont {Brinkman}, \citenamefont {LeBlanc},
  \citenamefont {Tsekenis}, \citenamefont {Friedman}, \citenamefont
  {Behringer}, \citenamefont {Denisov}, \citenamefont {Schall}, \citenamefont
  {Gu}, \citenamefont {Wright}, \citenamefont {Hufnagel}, \citenamefont
  {Jennings}, \citenamefont {Greer}, \citenamefont {Liaw}, \citenamefont
  {Becker}, \citenamefont {Dresen},\ and\ \citenamefont {Dahmen}}]{uhlsr2015}%
  \BibitemOpen
  \bibfield  {author} {\bibinfo {author} {\bibfnamefont {J.~T.}\ \bibnamefont
  {Uhl}}, \bibinfo {author} {\bibfnamefont {S.}~\bibnamefont {Pathak}},
  \bibinfo {author} {\bibfnamefont {D.}~\bibnamefont {Schorlemmer}}, \bibinfo
  {author} {\bibfnamefont {X.}~\bibnamefont {Liu}}, \bibinfo {author}
  {\bibfnamefont {R.}~\bibnamefont {Swindeman}}, \bibinfo {author}
  {\bibfnamefont {B.~A.~W.}\ \bibnamefont {Brinkman}}, \bibinfo {author}
  {\bibfnamefont {M.}~\bibnamefont {LeBlanc}}, \bibinfo {author} {\bibfnamefont
  {G.}~\bibnamefont {Tsekenis}}, \bibinfo {author} {\bibfnamefont
  {N.}~\bibnamefont {Friedman}}, \bibinfo {author} {\bibfnamefont
  {R.}~\bibnamefont {Behringer}}, \bibinfo {author} {\bibfnamefont
  {D.}~\bibnamefont {Denisov}}, \bibinfo {author} {\bibfnamefont
  {P.}~\bibnamefont {Schall}}, \bibinfo {author} {\bibfnamefont
  {X.}~\bibnamefont {Gu}}, \bibinfo {author} {\bibfnamefont {W.~J.}\
  \bibnamefont {Wright}}, \bibinfo {author} {\bibfnamefont {T.}~\bibnamefont
  {Hufnagel}}, \bibinfo {author} {\bibfnamefont {A.}~\bibnamefont {Jennings}},
  \bibinfo {author} {\bibfnamefont {J.~R.}\ \bibnamefont {Greer}}, \bibinfo
  {author} {\bibfnamefont {P.~K.}\ \bibnamefont {Liaw}}, \bibinfo {author}
  {\bibfnamefont {T.}~\bibnamefont {Becker}}, \bibinfo {author} {\bibfnamefont
  {G.}~\bibnamefont {Dresen}}, \ and\ \bibinfo {author} {\bibfnamefont {K.~A.}\
  \bibnamefont {Dahmen}},\ }\href {\doibase 10.1038/srep16493} {\bibfield
  {journal} {\bibinfo  {journal} {Scientific Reports}\ }\textbf {\bibinfo
  {volume} {5}},\ \bibinfo {pages} {16493} (\bibinfo {year}
  {2015})}\BibitemShut {NoStop}%
\bibitem [{\citenamefont {H\'ebraud}\ and\ \citenamefont
  {Lequeux}(1998)}]{hebraMCTPRL98}%
  \BibitemOpen
  \bibfield  {author} {\bibinfo {author} {\bibfnamefont {P.}~\bibnamefont
  {H\'ebraud}}\ and\ \bibinfo {author} {\bibfnamefont {F.}~\bibnamefont
  {Lequeux}},\ }\href {\doibase 10.1103/PhysRevLett.81.2934} {\bibfield
  {journal} {\bibinfo  {journal} {Phys. Rev. Lett.}\ }\textbf {\bibinfo
  {volume} {81}},\ \bibinfo {pages} {2934} (\bibinfo {year}
  {1998})}\BibitemShut {NoStop}%
\bibitem [{\citenamefont {Maloney}\ and\ \citenamefont
  {Lema\^{\i}tre}(2006)}]{maloneyPRE06a}%
  \BibitemOpen
  \bibfield  {author} {\bibinfo {author} {\bibfnamefont {C.~E.}\ \bibnamefont
  {Maloney}}\ and\ \bibinfo {author} {\bibfnamefont {A.}~\bibnamefont
  {Lema\^{\i}tre}},\ }\href {\doibase 10.1103/PhysRevE.74.016118} {\bibfield
  {journal} {\bibinfo  {journal} {Phys. Rev. E}\ }\textbf {\bibinfo {volume}
  {74}},\ \bibinfo {pages} {016118} (\bibinfo {year} {2006})}\BibitemShut
  {NoStop}%
\bibitem [{\citenamefont {Barrat}\ and\ \citenamefont
  {Lema{\i}tre}(2011)}]{BarratLemaitre2011}%
  \BibitemOpen
  \bibfield  {author} {\bibinfo {author} {\bibfnamefont {J.-L.}\ \bibnamefont
  {Barrat}}\ and\ \bibinfo {author} {\bibfnamefont {A.}~\bibnamefont
  {Lema{\i}tre}},\ }in\ \href@noop {} {\emph {\bibinfo {booktitle} {Dynamical
  Heterogeneities in Glasses, Colloids, and Granular Media}}},\ \bibinfo
  {series and number} {Oxford Science Publications},\ \bibinfo {editor} {edited
  by\ \bibinfo {editor} {\bibfnamefont {L.}~\bibnamefont {Berthier}}, \bibinfo
  {editor} {\bibfnamefont {G.}~\bibnamefont {Biroli}}, \bibinfo {editor}
  {\bibfnamefont {J.-P.}\ \bibnamefont {Bouchaud}}, \bibinfo {editor}
  {\bibfnamefont {L.}~\bibnamefont {Cipelletti}}, \ and\ \bibinfo {editor}
  {\bibfnamefont {W.}~\bibnamefont {van Saarloos}}}\ (\bibinfo  {publisher}
  {Oxford University Press},\ \bibinfo {address} {Oxford},\ \bibinfo {year}
  {2011})\ Chap.~\bibinfo {chapter} {8}, pp.\ \bibinfo {pages}
  {264--297}\BibitemShut {NoStop}%
\bibitem [{\citenamefont {Picard}\ \emph {et~al.}(2004)\citenamefont {Picard},
  \citenamefont {Ajdari}, \citenamefont {Lequeux},\ and\ \citenamefont
  {Bocquet}}]{PicardEPJE2004}%
  \BibitemOpen
  \bibfield  {author} {\bibinfo {author} {\bibfnamefont {G.}~\bibnamefont
  {Picard}}, \bibinfo {author} {\bibfnamefont {A.}~\bibnamefont {Ajdari}},
  \bibinfo {author} {\bibfnamefont {F.}~\bibnamefont {Lequeux}}, \ and\
  \bibinfo {author} {\bibfnamefont {L.}~\bibnamefont {Bocquet}},\ }\href@noop
  {} {\bibfield  {journal} {\bibinfo  {journal} {The European Physical Journal
  E}\ }\textbf {\bibinfo {volume} {15}},\ \bibinfo {pages} {371} (\bibinfo
  {year} {2004})}\BibitemShut {NoStop}%
\bibitem [{\citenamefont {Dahmen}\ \emph {et~al.}(2009)\citenamefont {Dahmen},
  \citenamefont {Ben-Zion},\ and\ \citenamefont {Uhl}}]{dahmenprl09}%
  \BibitemOpen
  \bibfield  {author} {\bibinfo {author} {\bibfnamefont {K.~A.}\ \bibnamefont
  {Dahmen}}, \bibinfo {author} {\bibfnamefont {Y.}~\bibnamefont {Ben-Zion}}, \
  and\ \bibinfo {author} {\bibfnamefont {J.~T.}\ \bibnamefont {Uhl}},\ }\href
  {\doibase 10.1103/PhysRevLett.102.175501} {\bibfield  {journal} {\bibinfo
  {journal} {Phys. Rev. Lett.}\ }\textbf {\bibinfo {volume} {102}},\ \bibinfo
  {pages} {175501} (\bibinfo {year} {2009})}\BibitemShut {NoStop}%
\bibitem [{\citenamefont {Khandare}\ and\ \citenamefont
  {Sastry}(2026)}]{khandare2026}%
  \BibitemOpen
  \bibfield  {author} {\bibinfo {author} {\bibfnamefont {P.}~\bibnamefont
  {Khandare}}\ and\ \bibinfo {author} {\bibfnamefont {S.}~\bibnamefont
  {Sastry}},\ }\href {https://arxiv.org/abs/2602.06174} {\enquote {\bibinfo
  {title} {Elastoplastic modelling of cyclic shear deformation of amorphous
  solids},}\ } (\bibinfo {year} {2026}),\ \Eprint
  {http://arxiv.org/abs/2602.06174} {arXiv:2602.06174 [cond-mat.soft]}
  \BibitemShut {NoStop}%
\bibitem [{\citenamefont {Falk}\ and\ \citenamefont
  {Langer}(1998)}]{falkpre98}%
  \BibitemOpen
  \bibfield  {author} {\bibinfo {author} {\bibfnamefont {M.~L.}\ \bibnamefont
  {Falk}}\ and\ \bibinfo {author} {\bibfnamefont {J.~S.}\ \bibnamefont
  {Langer}},\ }\href {\doibase 10.1103/PhysRevE.57.7192} {\bibfield  {journal}
  {\bibinfo  {journal} {Phys. Rev. E}\ }\textbf {\bibinfo {volume} {57}},\
  \bibinfo {pages} {7192} (\bibinfo {year} {1998})}\BibitemShut {NoStop}%
\bibitem [{\citenamefont {Hentschel}\ \emph {et~al.}(2011)\citenamefont
  {Hentschel}, \citenamefont {Karmakar}, \citenamefont {Lerner},\ and\
  \citenamefont {Procaccia}}]{HentschelPRE2011}%
  \BibitemOpen
  \bibfield  {author} {\bibinfo {author} {\bibfnamefont {H.~G.~E.}\
  \bibnamefont {Hentschel}}, \bibinfo {author} {\bibfnamefont {S.}~\bibnamefont
  {Karmakar}}, \bibinfo {author} {\bibfnamefont {E.}~\bibnamefont {Lerner}}, \
  and\ \bibinfo {author} {\bibfnamefont {I.}~\bibnamefont {Procaccia}},\
  }\href@noop {} {\bibfield  {journal} {\bibinfo  {journal} {Physical Review
  E}\ }\textbf {\bibinfo {volume} {83}},\ \bibinfo {pages} {061101} (\bibinfo
  {year} {2011})}\BibitemShut {NoStop}%
\bibitem [{\citenamefont {Talamali}\ \emph {et~al.}(2012)\citenamefont
  {Talamali}, \citenamefont {Pet{\"a}j{\"a}}, \citenamefont {Vandembroucq},\
  and\ \citenamefont {Roux}}]{TalamaliCRAS2012}%
  \BibitemOpen
  \bibfield  {author} {\bibinfo {author} {\bibfnamefont {M.}~\bibnamefont
  {Talamali}}, \bibinfo {author} {\bibfnamefont {V.}~\bibnamefont
  {Pet{\"a}j{\"a}}}, \bibinfo {author} {\bibfnamefont {D.}~\bibnamefont
  {Vandembroucq}}, \ and\ \bibinfo {author} {\bibfnamefont {S.}~\bibnamefont
  {Roux}},\ }\href@noop {} {\bibfield  {journal} {\bibinfo  {journal} {Comptes
  Rendus Mécanique}\ }\textbf {\bibinfo {volume} {340}},\ \bibinfo {pages}
  {275} (\bibinfo {year} {2012})}\BibitemShut {NoStop}%
\bibitem [{\citenamefont {Tyukodi}\ \emph {et~al.}(2016)\citenamefont
  {Tyukodi}, \citenamefont {Patinet}, \citenamefont {Roux},\ and\ \citenamefont
  {Vandembroucq}}]{TyukodiPRE16}%
  \BibitemOpen
  \bibfield  {author} {\bibinfo {author} {\bibfnamefont {B.}~\bibnamefont
  {Tyukodi}}, \bibinfo {author} {\bibfnamefont {S.}~\bibnamefont {Patinet}},
  \bibinfo {author} {\bibfnamefont {S.}~\bibnamefont {Roux}}, \ and\ \bibinfo
  {author} {\bibfnamefont {D.}~\bibnamefont {Vandembroucq}},\ }\href {\doibase
  10.1103/PhysRevE.93.063005} {\bibfield  {journal} {\bibinfo  {journal} {Phys.
  Rev. E}\ }\textbf {\bibinfo {volume} {93}},\ \bibinfo {pages} {063005}
  (\bibinfo {year} {2016})}\BibitemShut {NoStop}%
\bibitem [{\citenamefont {Lin}\ \emph {et~al.}(2014)\citenamefont {Lin},
  \citenamefont {Lerner}, \citenamefont {Rosso},\ and\ \citenamefont
  {Wyart}}]{linpnas14}%
  \BibitemOpen
  \bibfield  {author} {\bibinfo {author} {\bibfnamefont {J.}~\bibnamefont
  {Lin}}, \bibinfo {author} {\bibfnamefont {E.}~\bibnamefont {Lerner}},
  \bibinfo {author} {\bibfnamefont {A.}~\bibnamefont {Rosso}}, \ and\ \bibinfo
  {author} {\bibfnamefont {M.}~\bibnamefont {Wyart}},\ }\href {\doibase
  10.1073/pnas.1406391111} {\bibfield  {journal} {\bibinfo  {journal}
  {Proceedings of the National Academy of Sciences}\ }\textbf {\bibinfo
  {volume} {111}},\ \bibinfo {pages} {14382} (\bibinfo {year} {2014})},\
  \Eprint
  {http://arxiv.org/abs/https://www.pnas.org/content/111/40/14382.full.pdf}
  {https://www.pnas.org/content/111/40/14382.full.pdf} \BibitemShut {NoStop}%
\bibitem [{\citenamefont {Jaiswal}\ \emph {et~al.}(2016)\citenamefont
  {Jaiswal}, \citenamefont {Procaccia}, \citenamefont {Rainone},\ and\
  \citenamefont {Singh}}]{jaiswalprl16}%
  \BibitemOpen
  \bibfield  {author} {\bibinfo {author} {\bibfnamefont {P.~K.}\ \bibnamefont
  {Jaiswal}}, \bibinfo {author} {\bibfnamefont {I.}~\bibnamefont {Procaccia}},
  \bibinfo {author} {\bibfnamefont {C.}~\bibnamefont {Rainone}}, \ and\
  \bibinfo {author} {\bibfnamefont {M.}~\bibnamefont {Singh}},\ }\href
  {\doibase 10.1103/PhysRevLett.116.085501} {\bibfield  {journal} {\bibinfo
  {journal} {Phys. Rev. Lett.}\ }\textbf {\bibinfo {volume} {116}},\ \bibinfo
  {pages} {085501} (\bibinfo {year} {2016})}\BibitemShut {NoStop}%
\bibitem [{\citenamefont {Parisi}\ \emph {et~al.}(2017)\citenamefont {Parisi},
  \citenamefont {Procaccia}, \citenamefont {Rainone},\ and\ \citenamefont
  {Singh}}]{parisipnas17}%
  \BibitemOpen
  \bibfield  {author} {\bibinfo {author} {\bibfnamefont {G.}~\bibnamefont
  {Parisi}}, \bibinfo {author} {\bibfnamefont {I.}~\bibnamefont {Procaccia}},
  \bibinfo {author} {\bibfnamefont {C.}~\bibnamefont {Rainone}}, \ and\
  \bibinfo {author} {\bibfnamefont {M.}~\bibnamefont {Singh}},\ }\href
  {\doibase 10.1073/pnas.1700075114} {\bibfield  {journal} {\bibinfo  {journal}
  {Proceedings of the National Academy of Sciences}\ }\textbf {\bibinfo
  {volume} {114}},\ \bibinfo {pages} {5577} (\bibinfo {year} {2017})},\ \Eprint
  {http://arxiv.org/abs/https://www.pnas.org/content/114/22/5577.full.pdf}
  {https://www.pnas.org/content/114/22/5577.full.pdf} \BibitemShut {NoStop}%
\bibitem [{\citenamefont {Urbani}\ and\ \citenamefont
  {Zamponi}(2017)}]{urbani2017b}%
  \BibitemOpen
  \bibfield  {author} {\bibinfo {author} {\bibfnamefont {P.}~\bibnamefont
  {Urbani}}\ and\ \bibinfo {author} {\bibfnamefont {F.}~\bibnamefont
  {Zamponi}},\ }\href@noop {} {\bibfield  {journal} {\bibinfo  {journal}
  {Physical Review Letters}\ }\textbf {\bibinfo {volume} {118}},\ \bibinfo
  {pages} {38001} (\bibinfo {year} {2017})}\BibitemShut {NoStop}%
\bibitem [{\citenamefont {Ozawa}\ \emph {et~al.}(2018)\citenamefont {Ozawa},
  \citenamefont {Berthier}, \citenamefont {Biroli}, \citenamefont {Rosso},\
  and\ \citenamefont {Tarjus}}]{ozawapnas2018}%
  \BibitemOpen
  \bibfield  {author} {\bibinfo {author} {\bibfnamefont {M.}~\bibnamefont
  {Ozawa}}, \bibinfo {author} {\bibfnamefont {L.}~\bibnamefont {Berthier}},
  \bibinfo {author} {\bibfnamefont {G.}~\bibnamefont {Biroli}}, \bibinfo
  {author} {\bibfnamefont {A.}~\bibnamefont {Rosso}}, \ and\ \bibinfo {author}
  {\bibfnamefont {G.}~\bibnamefont {Tarjus}},\ }\href {\doibase
  10.1073/pnas.1806156115} {\bibfield  {journal} {\bibinfo  {journal}
  {Proceedings of the National Academy of Sciences}\ }\textbf {\bibinfo
  {volume} {115}},\ \bibinfo {pages} {6656} (\bibinfo {year}
  {2018})}\BibitemShut {NoStop}%
\bibitem [{\citenamefont {Popovi{\'c}}\ \emph {et~al.}(2018)\citenamefont
  {Popovi{\'c}}, \citenamefont {de~Geus},\ and\ \citenamefont
  {Wyart}}]{popovic2018a}%
  \BibitemOpen
  \bibfield  {author} {\bibinfo {author} {\bibfnamefont {M.}~\bibnamefont
  {Popovi{\'c}}}, \bibinfo {author} {\bibfnamefont {T.~W.}\ \bibnamefont
  {de~Geus}}, \ and\ \bibinfo {author} {\bibfnamefont {M.}~\bibnamefont
  {Wyart}},\ }\href@noop {} {\bibfield  {journal} {\bibinfo  {journal}
  {Physical Review E}\ }\textbf {\bibinfo {volume} {98}},\ \bibinfo {pages}
  {040901} (\bibinfo {year} {2018})}\BibitemShut {NoStop}%
\bibitem [{\citenamefont {Barbot}\ \emph {et~al.}(2020)\citenamefont {Barbot},
  \citenamefont {Lerbinger}, \citenamefont {Lema\^{\i}tre}, \citenamefont
  {Vandembroucq},\ and\ \citenamefont {Patinet}}]{patinetpre2020}%
  \BibitemOpen
  \bibfield  {author} {\bibinfo {author} {\bibfnamefont {A.}~\bibnamefont
  {Barbot}}, \bibinfo {author} {\bibfnamefont {M.}~\bibnamefont {Lerbinger}},
  \bibinfo {author} {\bibfnamefont {A.}~\bibnamefont {Lema\^{\i}tre}}, \bibinfo
  {author} {\bibfnamefont {D.}~\bibnamefont {Vandembroucq}}, \ and\ \bibinfo
  {author} {\bibfnamefont {S.}~\bibnamefont {Patinet}},\ }\href@noop {}
  {\bibfield  {journal} {\bibinfo  {journal} {Phys. Rev. E}\ }\textbf {\bibinfo
  {volume} {101}},\ \bibinfo {pages} {033001} (\bibinfo {year}
  {2020})}\BibitemShut {NoStop}%
\bibitem [{\citenamefont {Yeh}\ \emph {et~al.}(2020)\citenamefont {Yeh},
  \citenamefont {Ozawa}, \citenamefont {Miyazaki}, \citenamefont {Kawasaki},\
  and\ \citenamefont {Berthier}}]{yehprl20}%
  \BibitemOpen
  \bibfield  {author} {\bibinfo {author} {\bibfnamefont {W.-T.}\ \bibnamefont
  {Yeh}}, \bibinfo {author} {\bibfnamefont {M.}~\bibnamefont {Ozawa}}, \bibinfo
  {author} {\bibfnamefont {K.}~\bibnamefont {Miyazaki}}, \bibinfo {author}
  {\bibfnamefont {T.}~\bibnamefont {Kawasaki}}, \ and\ \bibinfo {author}
  {\bibfnamefont {L.}~\bibnamefont {Berthier}},\ }\href {\doibase
  10.1103/PhysRevLett.124.225502} {\bibfield  {journal} {\bibinfo  {journal}
  {Phys. Rev. Lett.}\ }\textbf {\bibinfo {volume} {124}},\ \bibinfo {pages}
  {225502} (\bibinfo {year} {2020})}\BibitemShut {NoStop}%
\bibitem [{\citenamefont {Bhaumik}\ \emph {et~al.}(2021)\citenamefont
  {Bhaumik}, \citenamefont {Foffi},\ and\ \citenamefont
  {Sastry}}]{BhaumikPNAS21}%
  \BibitemOpen
  \bibfield  {author} {\bibinfo {author} {\bibfnamefont {H.}~\bibnamefont
  {Bhaumik}}, \bibinfo {author} {\bibfnamefont {G.}~\bibnamefont {Foffi}}, \
  and\ \bibinfo {author} {\bibfnamefont {S.}~\bibnamefont {Sastry}},\ }\href
  {\doibase 10.1073/pnas.2100227118} {\bibfield  {journal} {\bibinfo  {journal}
  {Proceedings of the National Academy of Sciences}\ }\textbf {\bibinfo
  {volume} {118}} (\bibinfo {year} {2021}),\
  10.1073/pnas.2100227118}\BibitemShut {NoStop}%
\bibitem [{\citenamefont {Sastry}(2021)}]{sastry2020models}%
  \BibitemOpen
  \bibfield  {author} {\bibinfo {author} {\bibfnamefont {S.}~\bibnamefont
  {Sastry}},\ }\href {\doibase 10.1103/PhysRevLett.126.255501} {\bibfield
  {journal} {\bibinfo  {journal} {Phys. Rev. Lett.}\ }\textbf {\bibinfo
  {volume} {126}},\ \bibinfo {pages} {255501} (\bibinfo {year}
  {2021})}\BibitemShut {NoStop}%
\bibitem [{\citenamefont {Cates}(1990)}]{Cates1990}%
  \BibitemOpen
  \bibfield  {author} {\bibinfo {author} {\bibfnamefont {M.~E.}\ \bibnamefont
  {Cates}},\ }\href {\doibase 10.1021/j100364a063} {\bibfield  {journal}
  {\bibinfo  {journal} {The Journal of Physical Chemistry}\ }\textbf {\bibinfo
  {volume} {94}},\ \bibinfo {pages} {371} (\bibinfo {year} {1990})}\BibitemShut
  {NoStop}%
\bibitem [{\citenamefont {Cates}\ and\ \citenamefont
  {Fielding}(2006)}]{Cates2006}%
  \BibitemOpen
  \bibfield  {author} {\bibinfo {author} {\bibfnamefont {M.~E.}\ \bibnamefont
  {Cates}}\ and\ \bibinfo {author} {\bibfnamefont {S.~M.}\ \bibnamefont
  {Fielding}},\ }\href {\doibase 10.1080/00018730601082029} {\bibfield
  {journal} {\bibinfo  {journal} {Advances in Physics}\ }\textbf {\bibinfo
  {volume} {55}},\ \bibinfo {pages} {799} (\bibinfo {year} {2006})}\BibitemShut
  {NoStop}%
\bibitem [{\citenamefont {Olmsted}(2008)}]{Olmsted2008}%
  \BibitemOpen
  \bibfield  {author} {\bibinfo {author} {\bibfnamefont {P.~D.}\ \bibnamefont
  {Olmsted}},\ }\href {\doibase 10.1007/s00397-008-0260-9} {\bibfield
  {journal} {\bibinfo  {journal} {Rheologica Acta}\ }\textbf {\bibinfo {volume}
  {47}},\ \bibinfo {pages} {283} (\bibinfo {year} {2008})}\BibitemShut
  {NoStop}%
\bibitem [{\citenamefont {Moorcroft}\ \emph {et~al.}(2011)\citenamefont
  {Moorcroft}, \citenamefont {Cates},\ and\ \citenamefont
  {Fielding}}]{MoorcroftPRL2011}%
  \BibitemOpen
  \bibfield  {author} {\bibinfo {author} {\bibfnamefont {R.~L.}\ \bibnamefont
  {Moorcroft}}, \bibinfo {author} {\bibfnamefont {M.~E.}\ \bibnamefont
  {Cates}}, \ and\ \bibinfo {author} {\bibfnamefont {S.~M.}\ \bibnamefont
  {Fielding}},\ }\href {\doibase 10.1103/PhysRevLett.106.055502} {\bibfield
  {journal} {\bibinfo  {journal} {Phys. Rev. Lett.}\ }\textbf {\bibinfo
  {volume} {106}},\ \bibinfo {pages} {055502} (\bibinfo {year}
  {2011})}\BibitemShut {NoStop}%
\bibitem [{\citenamefont {Moorcroft}\ and\ \citenamefont
  {Fielding}(2013)}]{MoorcroftPRL2013}%
  \BibitemOpen
  \bibfield  {author} {\bibinfo {author} {\bibfnamefont {R.~L.}\ \bibnamefont
  {Moorcroft}}\ and\ \bibinfo {author} {\bibfnamefont {S.~M.}\ \bibnamefont
  {Fielding}},\ }\href {\doibase 10.1103/PhysRevLett.110.086001} {\bibfield
  {journal} {\bibinfo  {journal} {Phys. Rev. Lett.}\ }\textbf {\bibinfo
  {volume} {110}},\ \bibinfo {pages} {086001} (\bibinfo {year}
  {2013})}\BibitemShut {NoStop}%
\bibitem [{\citenamefont {Vasisht}\ \emph {et~al.}(2023)\citenamefont
  {Vasisht}, \citenamefont {Goff}, \citenamefont {Martens},\ and\ \citenamefont
  {Barrat}}]{VasishtRPJE2023}%
  \BibitemOpen
  \bibfield  {author} {\bibinfo {author} {\bibfnamefont {V.~V.}\ \bibnamefont
  {Vasisht}}, \bibinfo {author} {\bibfnamefont {M.~L.}\ \bibnamefont {Goff}},
  \bibinfo {author} {\bibfnamefont {K.}~\bibnamefont {Martens}}, \ and\
  \bibinfo {author} {\bibfnamefont {J.-L.}\ \bibnamefont {Barrat}},\ }\href
  {\doibase 10.1140/epje/s10189-023-00367-7} {\bibfield  {journal} {\bibinfo
  {journal} {Eur. Phys. J. E}\ }\textbf {\bibinfo {volume} {46}},\ \bibinfo
  {pages} {106} (\bibinfo {year} {2023})}\BibitemShut {NoStop}%
\bibitem [{\citenamefont {Lewandowski}\ and\ \citenamefont
  {Greer}(2006)}]{LewandowskiNatMat2006}%
  \BibitemOpen
  \bibfield  {author} {\bibinfo {author} {\bibfnamefont {J.~J.}\ \bibnamefont
  {Lewandowski}}\ and\ \bibinfo {author} {\bibfnamefont {A.~L.}\ \bibnamefont
  {Greer}},\ }\href {\doibase 10.1038/nmat1536} {\bibfield  {journal} {\bibinfo
   {journal} {Nature Materials}\ }\textbf {\bibinfo {volume} {5}},\ \bibinfo
  {pages} {15} (\bibinfo {year} {2006})}\BibitemShut {NoStop}%
\bibitem [{\citenamefont {Dai}(2012)}]{Dai2012MetlicGlassSB}%
  \BibitemOpen
  \bibfield  {author} {\bibinfo {author} {\bibfnamefont {L.~H.}\ \bibnamefont
  {Dai}},\ }in\ \href {\doibase
  https://doi.org/10.1016/B978-0-08-097781-2.00008-3} {\emph {\bibinfo
  {booktitle} {Adiabatic Shear Localization (Second Edition)}}},\ \bibinfo
  {editor} {edited by\ \bibinfo {editor} {\bibfnamefont {B.}~\bibnamefont
  {Dodd}}\ and\ \bibinfo {editor} {\bibfnamefont {Y.}~\bibnamefont {Bai}}}\
  (\bibinfo  {publisher} {Elsevier},\ \bibinfo {address} {Oxford},\ \bibinfo
  {year} {2012})\ \bibinfo {edition} {second edition}\ ed.,\ pp.\ \bibinfo
  {pages} {311--361}\BibitemShut {NoStop}%
\bibitem [{\citenamefont {Dasgupta}\ \emph {et~al.}(2012)\citenamefont
  {Dasgupta}, \citenamefont {Hentschel},\ and\ \citenamefont
  {Procaccia}}]{Dasgupta2012}%
  \BibitemOpen
  \bibfield  {author} {\bibinfo {author} {\bibfnamefont {R.}~\bibnamefont
  {Dasgupta}}, \bibinfo {author} {\bibfnamefont {H.~G.~E.}\ \bibnamefont
  {Hentschel}}, \ and\ \bibinfo {author} {\bibfnamefont {I.}~\bibnamefont
  {Procaccia}},\ }\href {\doibase 10.1103/PhysRevLett.109.255502} {\bibfield
  {journal} {\bibinfo  {journal} {Physical Review Letters}\ }\textbf {\bibinfo
  {volume} {109}},\ \bibinfo {pages} {255502} (\bibinfo {year}
  {2012})}\BibitemShut {NoStop}%
\bibitem [{\citenamefont {Kumar}\ and\ \citenamefont
  {Procaccia}(2026)}]{kumarPNAS2026}%
  \BibitemOpen
  \bibfield  {author} {\bibinfo {author} {\bibfnamefont {A.}~\bibnamefont
  {Kumar}}\ and\ \bibinfo {author} {\bibfnamefont {I.}~\bibnamefont
  {Procaccia}},\ }\href {\doibase 10.1073/pnas.2607028123} {\bibfield
  {journal} {\bibinfo  {journal} {Proceedings of the National Academy of
  Sciences}\ }\textbf {\bibinfo {volume} {123}},\ \bibinfo {pages}
  {e2607028123} (\bibinfo {year} {2026})}\BibitemShut {NoStop}%
\bibitem [{\citenamefont {Fu}\ \emph {et~al.}(2026)\citenamefont {Fu},
  \citenamefont {Jin}, \citenamefont {Kumar},\ and\ \citenamefont
  {Procaccia}}]{fu2026shearbandingamorphoussolids}%
  \BibitemOpen
  \bibfield  {author} {\bibinfo {author} {\bibfnamefont {Y.}~\bibnamefont
  {Fu}}, \bibinfo {author} {\bibfnamefont {Y.}~\bibnamefont {Jin}}, \bibinfo
  {author} {\bibfnamefont {A.}~\bibnamefont {Kumar}}, \ and\ \bibinfo {author}
  {\bibfnamefont {I.}~\bibnamefont {Procaccia}},\ }\href
  {https://arxiv.org/abs/2606.08540} {\  (\bibinfo {year} {2026})},\ \Eprint
  {http://arxiv.org/abs/2606.08540} {arXiv:2606.08540 [cond-mat.soft]}
  \BibitemShut {NoStop}%
\bibitem [{\citenamefont {Cohen}\ \emph {et~al.}(2006)\citenamefont {Cohen},
  \citenamefont {Davidovitch}, \citenamefont {Schofield}, \citenamefont
  {Brenner},\ and\ \citenamefont {Weitz}}]{CohenPRL06}%
  \BibitemOpen
  \bibfield  {author} {\bibinfo {author} {\bibfnamefont {I.}~\bibnamefont
  {Cohen}}, \bibinfo {author} {\bibfnamefont {B.}~\bibnamefont {Davidovitch}},
  \bibinfo {author} {\bibfnamefont {A.~B.}\ \bibnamefont {Schofield}}, \bibinfo
  {author} {\bibfnamefont {M.~P.}\ \bibnamefont {Brenner}}, \ and\ \bibinfo
  {author} {\bibfnamefont {D.~A.}\ \bibnamefont {Weitz}},\ }\href {\doibase
  10.1103/PhysRevLett.97.215502} {\bibfield  {journal} {\bibinfo  {journal}
  {Phys. Rev. Lett.}\ }\textbf {\bibinfo {volume} {97}},\ \bibinfo {pages}
  {215502} (\bibinfo {year} {2006})}\BibitemShut {NoStop}%
\bibitem [{\citenamefont {Fiocco}\ \emph {et~al.}(2013)\citenamefont {Fiocco},
  \citenamefont {Foffi},\ and\ \citenamefont {Sastry}}]{fioccopre13}%
  \BibitemOpen
  \bibfield  {author} {\bibinfo {author} {\bibfnamefont {D.}~\bibnamefont
  {Fiocco}}, \bibinfo {author} {\bibfnamefont {G.}~\bibnamefont {Foffi}}, \
  and\ \bibinfo {author} {\bibfnamefont {S.}~\bibnamefont {Sastry}},\ }\href
  {\doibase 10.1103/PhysRevE.88.020301} {\bibfield  {journal} {\bibinfo
  {journal} {Phys. Rev. E}\ }\textbf {\bibinfo {volume} {88}},\ \bibinfo
  {pages} {020301} (\bibinfo {year} {2013})}\BibitemShut {NoStop}%
\bibitem [{\citenamefont {Fiocco}\ \emph {et~al.}(2014)\citenamefont {Fiocco},
  \citenamefont {Foffi},\ and\ \citenamefont {Sastry}}]{fioccoprl14}%
  \BibitemOpen
  \bibfield  {author} {\bibinfo {author} {\bibfnamefont {D.}~\bibnamefont
  {Fiocco}}, \bibinfo {author} {\bibfnamefont {G.}~\bibnamefont {Foffi}}, \
  and\ \bibinfo {author} {\bibfnamefont {S.}~\bibnamefont {Sastry}},\ }\href
  {\doibase 10.1103/PhysRevLett.112.025702} {\bibfield  {journal} {\bibinfo
  {journal} {Phys. Rev. Lett.}\ }\textbf {\bibinfo {volume} {112}},\ \bibinfo
  {pages} {025702} (\bibinfo {year} {2014})}\BibitemShut {NoStop}%
\bibitem [{\citenamefont {Regev}\ \emph {et~al.}(2015)\citenamefont {Regev},
  \citenamefont {Weber}, \citenamefont {Reichhardt}, \citenamefont {Dahmen},\
  and\ \citenamefont {Lookman}}]{regev2015reversibility}%
  \BibitemOpen
  \bibfield  {author} {\bibinfo {author} {\bibfnamefont {I.}~\bibnamefont
  {Regev}}, \bibinfo {author} {\bibfnamefont {J.}~\bibnamefont {Weber}},
  \bibinfo {author} {\bibfnamefont {C.}~\bibnamefont {Reichhardt}}, \bibinfo
  {author} {\bibfnamefont {K.~A.}\ \bibnamefont {Dahmen}}, \ and\ \bibinfo
  {author} {\bibfnamefont {T.}~\bibnamefont {Lookman}},\ }\href@noop {}
  {\bibfield  {journal} {\bibinfo  {journal} {Nature Communications}\ }\textbf
  {\bibinfo {volume} {6}},\ \bibinfo {pages} {8805} (\bibinfo {year}
  {2015})}\BibitemShut {NoStop}%
\bibitem [{\citenamefont {Leishangthem}\ \emph {et~al.}(2017)\citenamefont
  {Leishangthem}, \citenamefont {Parmar},\ and\ \citenamefont
  {Sastry}}]{leishangthem2017}%
  \BibitemOpen
  \bibfield  {author} {\bibinfo {author} {\bibfnamefont {P.}~\bibnamefont
  {Leishangthem}}, \bibinfo {author} {\bibfnamefont {A.~D.~S.}\ \bibnamefont
  {Parmar}}, \ and\ \bibinfo {author} {\bibfnamefont {S.}~\bibnamefont
  {Sastry}},\ }\href {http://dx.doi.org/10.1038/ncomms14653} {\bibfield
  {journal} {\bibinfo  {journal} {Nature Communications}\ }\textbf {\bibinfo
  {volume} {8}},\ \bibinfo {pages} {14653} (\bibinfo {year}
  {2017})}\BibitemShut {NoStop}%
\bibitem [{\citenamefont {Parmar}\ \emph {et~al.}(2019)\citenamefont {Parmar},
  \citenamefont {Kumar},\ and\ \citenamefont {Sastry}}]{parmarPRX2019}%
  \BibitemOpen
  \bibfield  {author} {\bibinfo {author} {\bibfnamefont {A.~D.~S.}\
  \bibnamefont {Parmar}}, \bibinfo {author} {\bibfnamefont {S.}~\bibnamefont
  {Kumar}}, \ and\ \bibinfo {author} {\bibfnamefont {S.}~\bibnamefont
  {Sastry}},\ }\href {\doibase 10.1103/PhysRevX.9.021018} {\bibfield  {journal}
  {\bibinfo  {journal} {Phys. Rev. X}\ }\textbf {\bibinfo {volume} {9}},\
  \bibinfo {pages} {021018} (\bibinfo {year} {2019})}\BibitemShut {NoStop}%
\bibitem [{\citenamefont {Knowlton}\ \emph {et~al.}(2014)\citenamefont
  {Knowlton}, \citenamefont {Pine},\ and\ \citenamefont
  {Cipelletti}}]{knowltonsm14}%
  \BibitemOpen
  \bibfield  {author} {\bibinfo {author} {\bibfnamefont {E.~D.}\ \bibnamefont
  {Knowlton}}, \bibinfo {author} {\bibfnamefont {D.~J.}\ \bibnamefont {Pine}},
  \ and\ \bibinfo {author} {\bibfnamefont {L.}~\bibnamefont {Cipelletti}},\
  }\href {\doibase 10.1039/C4SM00531G} {\bibfield  {journal} {\bibinfo
  {journal} {Soft Matter}\ }\textbf {\bibinfo {volume} {10}},\ \bibinfo {pages}
  {6931} (\bibinfo {year} {2014})}\BibitemShut {NoStop}%
\bibitem [{\citenamefont {Hima~Nagamanasa}\ \emph {et~al.}(2014)\citenamefont
  {Hima~Nagamanasa}, \citenamefont {Gokhale}, \citenamefont {Sood},\ and\
  \citenamefont {Ganapathy}}]{nagamanasapre14}%
  \BibitemOpen
  \bibfield  {author} {\bibinfo {author} {\bibfnamefont {K.}~\bibnamefont
  {Hima~Nagamanasa}}, \bibinfo {author} {\bibfnamefont {S.}~\bibnamefont
  {Gokhale}}, \bibinfo {author} {\bibfnamefont {A.~K.}\ \bibnamefont {Sood}}, \
  and\ \bibinfo {author} {\bibfnamefont {R.}~\bibnamefont {Ganapathy}},\ }\href
  {\doibase 10.1103/PhysRevE.89.062308} {\bibfield  {journal} {\bibinfo
  {journal} {Phys. Rev. E}\ }\textbf {\bibinfo {volume} {89}},\ \bibinfo
  {pages} {062308} (\bibinfo {year} {2014})}\BibitemShut {NoStop}%
\bibitem [{\citenamefont {Kawasaki}\ and\ \citenamefont
  {Berthier}(2016)}]{kawasakipre16}%
  \BibitemOpen
  \bibfield  {author} {\bibinfo {author} {\bibfnamefont {T.}~\bibnamefont
  {Kawasaki}}\ and\ \bibinfo {author} {\bibfnamefont {L.}~\bibnamefont
  {Berthier}},\ }\href {\doibase 10.1103/PhysRevE.94.022615} {\bibfield
  {journal} {\bibinfo  {journal} {Phys. Rev. E}\ }\textbf {\bibinfo {volume}
  {94}},\ \bibinfo {pages} {022615} (\bibinfo {year} {2016})}\BibitemShut
  {NoStop}%
\bibitem [{\citenamefont {Jagla}(2007)}]{jaglaPRE07meso}%
  \BibitemOpen
  \bibfield  {author} {\bibinfo {author} {\bibfnamefont {E.~A.}\ \bibnamefont
  {Jagla}},\ }\href {\doibase 10.1103/PhysRevE.76.046119} {\bibfield  {journal}
  {\bibinfo  {journal} {Phys. Rev. E}\ }\textbf {\bibinfo {volume} {76}},\
  \bibinfo {pages} {046119} (\bibinfo {year} {2007})}\BibitemShut {NoStop}%
\bibitem [{\citenamefont {Martens}\ \emph {et~al.}(2012)\citenamefont
  {Martens}, \citenamefont {Bocquet},\ and\ \citenamefont
  {Barrat}}]{martenssm12}%
  \BibitemOpen
  \bibfield  {author} {\bibinfo {author} {\bibfnamefont {K.}~\bibnamefont
  {Martens}}, \bibinfo {author} {\bibfnamefont {L.}~\bibnamefont {Bocquet}}, \
  and\ \bibinfo {author} {\bibfnamefont {J.-L.}\ \bibnamefont {Barrat}},\
  }\href {\doibase 10.1039/C2SM07090A} {\bibfield  {journal} {\bibinfo
  {journal} {Soft Matter}\ }\textbf {\bibinfo {volume} {8}},\ \bibinfo {pages}
  {4197} (\bibinfo {year} {2012})}\BibitemShut {NoStop}%
\bibitem [{\citenamefont {Divoux}\ \emph {et~al.}(2016)\citenamefont {Divoux},
  \citenamefont {Fardin}, \citenamefont {Manneville},\ and\ \citenamefont
  {Lerouge}}]{Divoux2016}%
  \BibitemOpen
  \bibfield  {author} {\bibinfo {author} {\bibfnamefont {T.}~\bibnamefont
  {Divoux}}, \bibinfo {author} {\bibfnamefont {M.~A.}\ \bibnamefont {Fardin}},
  \bibinfo {author} {\bibfnamefont {S.}~\bibnamefont {Manneville}}, \ and\
  \bibinfo {author} {\bibfnamefont {S.}~\bibnamefont {Lerouge}},\ }\href
  {\doibase 10.1146/annurev-fluid-122414-034416} {\bibfield  {journal}
  {\bibinfo  {journal} {Annual Review of Fluid Mechanics}\ }\textbf {\bibinfo
  {volume} {48}},\ \bibinfo {pages} {81} (\bibinfo {year} {2016})}\BibitemShut
  {NoStop}%
\bibitem [{\citenamefont {Pan}\ \emph {et~al.}(2011)\citenamefont {Pan},
  \citenamefont {Chen}, \citenamefont {Liu},\ and\ \citenamefont
  {Li}}]{PanActaMat2011}%
  \BibitemOpen
  \bibfield  {author} {\bibinfo {author} {\bibfnamefont {J.}~\bibnamefont
  {Pan}}, \bibinfo {author} {\bibfnamefont {Q.}~\bibnamefont {Chen}}, \bibinfo
  {author} {\bibfnamefont {L.}~\bibnamefont {Liu}}, \ and\ \bibinfo {author}
  {\bibfnamefont {Y.}~\bibnamefont {Li}},\ }\href {\doibase
  https://doi.org/10.1016/j.actamat.2011.04.047} {\bibfield  {journal}
  {\bibinfo  {journal} {Acta Materialia}\ }\textbf {\bibinfo {volume} {59}},\
  \bibinfo {pages} {5146} (\bibinfo {year} {2011})}\BibitemShut {NoStop}%
\bibitem [{\citenamefont {Miracle}\ \emph {et~al.}(2011)\citenamefont
  {Miracle}, \citenamefont {Concustell}, \citenamefont {Zhang}, \citenamefont
  {Yavari},\ and\ \citenamefont {Greer}}]{Miracle2011}%
  \BibitemOpen
  \bibfield  {author} {\bibinfo {author} {\bibfnamefont {D.~B.}\ \bibnamefont
  {Miracle}}, \bibinfo {author} {\bibfnamefont {A.}~\bibnamefont {Concustell}},
  \bibinfo {author} {\bibfnamefont {Y.}~\bibnamefont {Zhang}}, \bibinfo
  {author} {\bibfnamefont {A.~R.}\ \bibnamefont {Yavari}}, \ and\ \bibinfo
  {author} {\bibfnamefont {A.~L.}\ \bibnamefont {Greer}},\ }\href@noop {}
  {\bibfield  {journal} {\bibinfo  {journal} {Acta Materialia}\ }\textbf
  {\bibinfo {volume} {59}},\ \bibinfo {pages} {2831} (\bibinfo {year}
  {2011})}\BibitemShut {NoStop}%
\bibitem [{\citenamefont {Das}\ \emph {et~al.}(2022)\citenamefont {Das},
  \citenamefont {Parmar},\ and\ \citenamefont {Sastry}}]{dasJCP22annealing}%
  \BibitemOpen
  \bibfield  {author} {\bibinfo {author} {\bibfnamefont {P.}~\bibnamefont
  {Das}}, \bibinfo {author} {\bibfnamefont {A.~D.~S.}\ \bibnamefont {Parmar}},
  \ and\ \bibinfo {author} {\bibfnamefont {S.}~\bibnamefont {Sastry}},\ }\href
  {\doibase 10.1063/5.0100523} {\bibfield  {journal} {\bibinfo  {journal} {The
  Journal of Chemical Physics}\ }\textbf {\bibinfo {volume} {157}},\ \bibinfo
  {pages} {044501} (\bibinfo {year} {2022})}\BibitemShut {NoStop}%
\bibitem [{\citenamefont {Salerno}\ and\ \citenamefont
  {Robbins}(2013)}]{salernoPRE13}%
  \BibitemOpen
  \bibfield  {author} {\bibinfo {author} {\bibfnamefont {K.~M.}\ \bibnamefont
  {Salerno}}\ and\ \bibinfo {author} {\bibfnamefont {M.~O.}\ \bibnamefont
  {Robbins}},\ }\href {\doibase 10.1103/PhysRevE.88.062206} {\bibfield
  {journal} {\bibinfo  {journal} {Phys. Rev. E}\ }\textbf {\bibinfo {volume}
  {88}},\ \bibinfo {pages} {062206} (\bibinfo {year} {2013})}\BibitemShut
  {NoStop}%
\bibitem [{\citenamefont {Maity}\ \emph {et~al.}(2026)\citenamefont {Maity},
  \citenamefont {Bhaumik}, \citenamefont {Athani},\ and\ \citenamefont
  {Sastry}}]{MaityNatPhys2026}%
  \BibitemOpen
  \bibfield  {author} {\bibinfo {author} {\bibfnamefont {S.}~\bibnamefont
  {Maity}}, \bibinfo {author} {\bibfnamefont {H.}~\bibnamefont {Bhaumik}},
  \bibinfo {author} {\bibfnamefont {S.}~\bibnamefont {Athani}}, \ and\ \bibinfo
  {author} {\bibfnamefont {S.}~\bibnamefont {Sastry}},\ }\href {\doibase
  10.1038/s41567-026-03174-x} {\bibfield  {journal} {\bibinfo  {journal}
  {Nature Physics}\ }\textbf {\bibinfo {volume} {22}},\ \bibinfo {pages} {402}
  (\bibinfo {year} {2026})}\BibitemShut {NoStop}%
\bibitem [{\citenamefont {Louzguine-Luzgin}\ \emph {et~al.}(2021)\citenamefont
  {Louzguine-Luzgin}, \citenamefont {Trifonov}, \citenamefont {Ivanov},
  \citenamefont {Lu}, \citenamefont {Lubenchenko},\ and\ \citenamefont
  {Greer}}]{Luzgin2021ScRep}%
  \BibitemOpen
  \bibfield  {author} {\bibinfo {author} {\bibfnamefont {D.~V.}\ \bibnamefont
  {Louzguine-Luzgin}}, \bibinfo {author} {\bibfnamefont {A.~S.}\ \bibnamefont
  {Trifonov}}, \bibinfo {author} {\bibfnamefont {Y.~P.}\ \bibnamefont
  {Ivanov}}, \bibinfo {author} {\bibfnamefont {A.~K.~A.}\ \bibnamefont {Lu}},
  \bibinfo {author} {\bibfnamefont {A.~V.}\ \bibnamefont {Lubenchenko}}, \ and\
  \bibinfo {author} {\bibfnamefont {A.~L.}\ \bibnamefont {Greer}},\ }\href
  {\doibase 10.1038/s41598-021-92907-4} {\bibfield  {journal} {\bibinfo
  {journal} {Scientific Reports}\ }\textbf {\bibinfo {volume} {11}},\ \bibinfo
  {pages} {13650} (\bibinfo {year} {2021})}\BibitemShut {NoStop}%
\end{thebibliography}%

\end{document}